\documentclass{article}

\usepackage[preprint]{neurips_2026}

\makeatletter
\renewcommand{\@noticestring}{}   
\makeatother

\usepackage[utf8]{inputenc} 
\usepackage[T1]{fontenc}    
\usepackage{hyperref}       
\usepackage{url}            
\usepackage{booktabs}       
\usepackage{amsfonts}       
\usepackage{nicefrac}       
\usepackage{microtype}      
\usepackage{xcolor}         
\usepackage{amsmath}
\usepackage{graphicx}
\usepackage{float}

\usepackage{mathptmx}
\usepackage{amsmath,amssymb}
\usepackage{microtype}
\usepackage{hyperref}
\usepackage{xcolor}
\usepackage{wrapfig}
\usepackage{tikz}

\usepackage{xcolor}
\usepackage{wrapfig}
\usepackage{tikz}
\usetikzlibrary{arrows.meta,calc,decorations.pathreplacing,positioning}
\definecolor{cM}{HTML}{3D6FB6}     
\definecolor{cO}{HTML}{7A5BA6}     
\definecolor{cC}{HTML}{CF7A2B}     
\definecolor{cpos}{HTML}{3E9A6B}  
\definecolor{cteach}{HTML}{7C8AA8} 
\definecolor{cdisc}{HTML}{6B6B73}  
\definecolor{dat}{HTML}{C9A227}    
\definecolor{datf}{HTML}{FFF7DE}   
\colorlet{crow}{cM}  \colorlet{ccol}{cC}  \colorlet{cmask}{cM}  \colorlet{ctext}{cC}
\newcommand{\cpos}[1]{{\color{cpos}#1}}
\newcommand{\crow}[1]{{\color{crow}#1}}
\newcommand{\ccol}[1]{{\color{ccol}#1}}
\newcommand{\cmask}[1]{{\color{cmask}#1}}
\newcommand{\cteach}[1]{{\color{cteach}#1}}
\newcommand{\cdisc}[1]{{\color{cdisc}#1}}
\newcommand{\ctext}[1]{{\color{ctext}#1}}
\newcommand{\cM}[1]{{\color{cM}#1}}
\newcommand{\cO}[1]{{\color{cO}#1}}
\newcommand{\cC}[1]{{\color{cC}#1}}
\newcommand{\cfgchip}[4]{%
  \begin{scope}[shift={#1}]
    \foreach \b/\col [count=\i] in {#2/cM,#3/cO,#4/cC}{%
      \ifnum\b=1 \fill[\col,rounded corners=0.6pt] ({(\i-2)*0.25-0.105},-0.105) rectangle ++(0.21,0.21);
      \else \fill[white,rounded corners=0.6pt] ({(\i-2)*0.25-0.105},-0.105) rectangle ++(0.21,0.21);
            \draw[gray!55,line width=0.4pt,rounded corners=0.6pt] ({(\i-2)*0.25-0.105},-0.105) rectangle ++(0.21,0.21);\fi}
  \end{scope}}
\tikzset{
  sk/.style={font=\scriptsize,line join=round},
  tok/.style={draw=#1!70,fill=#1!10,rounded corners=1pt,inner xsep=1.6pt,inner ysep=1.2pt,
              font=\scriptsize\ttfamily,minimum height=9pt},
  dtok/.style={draw=dat,fill=datf,rounded corners=1pt,inner xsep=1.6pt,inner ysep=1.2pt,
              font=\scriptsize\ttfamily,minimum height=9pt,dash pattern=on 1.6pt off 0.9pt},
  mtok/.style={draw=cmask,fill=cmask!22,rounded corners=1pt,inner xsep=1.6pt,inner ysep=1.2pt,
              font=\scriptsize\ttfamily\bfseries,text=cmask!85!black,minimum height=9pt},
  skarrow/.style={-{Stealth[length=3pt,width=3pt]},line width=0.5pt},
}

\usetikzlibrary{arrows.meta,calc,decorations.pathreplacing,positioning}

\title{Learning Shared Crystal-Language Representations through Progressive Alignment}

\author{%
  \textbf{Xianrong Liu}\textsuperscript{1,$\ast$} \quad
  \textbf{David Ming Segura}\textsuperscript{2,3,$\ast$,$\dagger$} \quad
  \textbf{Jeremy Goumaz}\textsuperscript{2,$\ast$} \\
  \textbf{Philippe Schwaller}\textsuperscript{2,3,$\dagger$} \quad
  \textbf{Tong Xie}\textsuperscript{1,$\dagger$} \\ [1em]
  \textsuperscript{1}UNSW Sydney, Sydney, NSW, Australia \\
  \textsuperscript{2}Laboratory of Artificial Chemical Intelligence (LIAC), EPFL, Lausanne, Switzerland \\
  \textsuperscript{3}National Centre of Competence in Research (NCCR) Catalysis, EPFL, Lausanne, Switzerland \\
  \textsuperscript{$\ast$}These authors contributed equally to this work. \\
  \textsuperscript{$\dagger$}Corresponding authors \\
  \texttt{\{philippe.schwaller@epfl.ch, tong.xie@unsw.edu.au\}}
}

\begin{document}

\maketitle

\begin{abstract}

Text encoders are widely used for materials information retrieval, yet they have no explicit notion of periodic crystal structure. To a sentence encoder, a chemical formula, a space-group symbol, or a set of fractional coordinates is a sequence of ordinary tokens. Methods that connect crystal structures with language typically rely on separate structure and text encoders, leaving few options for embedding a crystal and its description with a single model. We introduce CheMatE-M, a single text-encoder architecture provided as two models: CheMatE-M-base for materials property prediction and CheMatE-M-contrastive for structure-language retrieval. Both models share one ModernBERT backbone trained in sequential stages: masked language modeling (MLM) on materials prose and Mat2Seq crystal serializations, contrastive alignment to a frozen Orb-v3 interatomic potential, and contrastive alignment between Mat2Seq structures and text descriptions. CheMatE-M-base uses the first two stages and CheMatE-M-contrastive uses all three. On Matbench linear probes, CheMatE-M-base ranks first among fifteen frozen text encoders (mean rank 1.86, compared with 13.71 before Orb-v3 alignment), also when baselines receive raw CIF inputs. CheMatE-M-contrastive ranks first on all six retrieval tasks when all encoders receive Mat2Seq inputs, significantly outperforming every evaluated model, while its mean property performance remains essentially unchanged (mean $R^2$ 0.492 vs.\ 0.494). Along the main training sequence, adding Orb-v3 alignment after MLM improves linear-probe performance on all seven Matbench regression tasks. Retrieval ablations across all eight training configurations show that structure–text alignment yields the largest gains. MLM alone has little effect on retrieval, but including it before text alignment improves mean MRR@10 both with and without Orb-v3 alignment.

\end{abstract}

\section{Introduction}

Knowledge about an inorganic material can be represented simultaneously in several forms: prose describing its synthesis and applications, a crystal structure specifying its lattice and atomic positions, and measured or calculated properties. These are handled by separate model families, so tasks that cross them, such as retrieving literature from a structure or querying a structural database in natural language, have no single representation to rely on. On the language side, domain-specific models have improved scientific information extraction from literature through continued pretraining on scientific text~\citep{SciBERT, MatBERT, MatSciBERT, CheMatE}. However, proficiency in materials text does not imply an understanding of crystal geometry. To a general-purpose text encoder, chemical formulas, space-group symbols, lattice parameters, and fractional coordinates remain ordinary tokens without an explicit connection to the physical system they encode. 

MatText showed that language models struggle to exploit geometric information across a range of textual crystal representations, while LLM4Mat-Bench similarly demonstrated the difficulty of predicting materials properties from composition, CIF, and textual descriptions using general-purpose language models~\citep{MatText, LLM4Mat-Bench}. Part of the challenge is that the same periodic crystal structure can admit multiple valid CIF representations: the choice of unit-cell basis, origin, and atom ordering can vary without changing the underlying structure. Consequently, a text encoder may encounter substantially different token sequences for crystallographically equivalent structures and must learn to ignore these representation-specific differences. Mat2Seq addresses this problem by converting equivalent descriptions into a deterministic one-dimensional representation that is invariant to periodic translations and SE(3) transformations~\citep{Mat2Seq}. Invariance alone, however, does not provide physical grounding, as a canonical structural sequence remains only a sequence unless the training objective teaches the encoder which geometric differences matter. 

Several works connect crystal structures with language through multimodal contrastive learning~\citep{CLICS, CLaSP, Chemeleon, CLaC, MultiMat, MatBind}, spanning crystal graphs, publication-linked structures, and text-guided generation. These methods establish the value of crystal-to-language alignment, but typically represent structures and text using separate modality-specific encoders connected through a shared projected space. Two recent studies are close to our setting. \citet{rubtsov_enhancing_2026} align chemical language models, including ModernBERT, to embeddings from the MultiMat crystal encoder~\citep{MultiMat} for composition-based property prediction. MatterChat instead connects frozen CHGNet or MACE interatomic-potential encoders to a frozen large language model through a trainable bridge \citep{MatterChat}. Neither yields a single encoder over full structures, as the former uses compositions rather than complete serialized structures, and the latter retains two encoders at inference. We investigate instead whether the internal representation of a universal machine-learned interatomic potential (MLIP) can be distilled into a standalone text encoder together with structure-language alignment, such that one model embeds both crystal serializations and natural-language descriptions without an atomistic branch at inference.

\begin{figure*}[h]
  \centering
  \includegraphics[width=\textwidth]{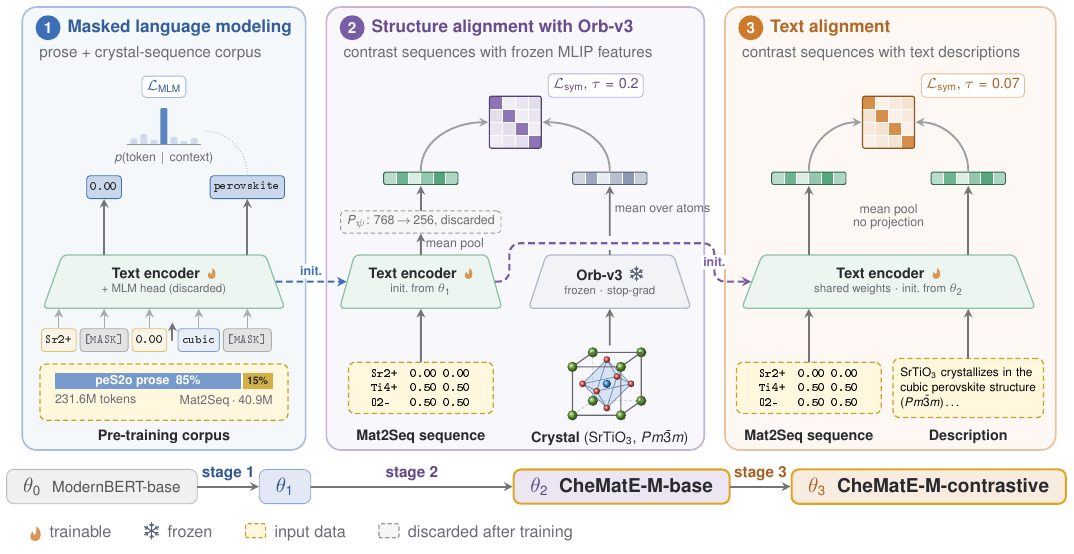}
  \caption{\textbf{Overview of the CheMatE-M multi-stage training pipeline.}
  \textbf{(1)~Masked language modeling.} Starting from ModernBERT-base ($\theta_0$),
  the encoder is trained with a masked language modeling objective
  ($\mathcal{L}_{\mathrm{MLM}}$) on a mixed corpus of scientific prose from peS2o (85\%)
  and Mat2Seq crystal sequences (15\%), so that it learns both natural language and the
  crystal-sequence format; the MLM head is then discarded.
  \textbf{(2)~Structure alignment with Orb-v3.} The encoder is initialized from
  $\theta_1$ and trained with the symmetric contrastive loss $\mathcal{L}_{\mathrm{sym}}$
  ($\tau=0.2$) to align projected, mean-pooled embeddings of Mat2Seq sequences with the
  mean-pooled atom representations of the same crystals from a frozen Orb-v3 interatomic
  potential (stop-gradient). No energies, forces or property labels are used, and the
  projection $P_\psi$ is discarded afterwards.
  \textbf{(3)~Text alignment.} Starting from $\theta_2$, a shared-weight encoder
  embeds each Mat2Seq sequence and its paired natural-language description, and
  $\mathcal{L}_{\mathrm{sym}}$ ($\tau=0.07$) pulls matched pairs together without a
  projection head.
  In the similarity matrices, matched (positive) pairs lie on the diagonal. Dashed
  arrows and the bottom strip trace the weights passed between stages. The final
  encoder, $\theta_3$, is CheMatE-M-contrastive; $\theta_2$ is CheMatE-M-base.
  Flame and snowflake icons mark trainable and frozen components, respectively; dashed
  grey boxes mark components discarded after training.}
  \label{fig:pipeline}
\end{figure*}

CheMatE-M extends our earlier CheMatE encoder for molecules and natural language~\citep{CheMatE} to periodic crystals. In this work, our approach involves three successive training stages on a single ModernBERT backbone: masked language modeling (MLM) over materials prose and Mat2Seq serializations; contrastive alignment to mean-pooled atom representations from a frozen Orb-v3 universal interatomic potential~\citep{Orb-v3}; and projection-free contrastive learning (CL) alignment between Mat2Seq structures and natural-language descriptions (see Figure \ref{fig:pipeline}). Orb-v3 serves only as a stop-gradient physics teacher, with no energies, forces, or property labels entering the objective. Because all auxiliary components are discarded after use and both modalities pass through the same encoder, the final model requires no graph encoder, bridge, adapter, or projection head at inference. We freeze the checkpoint produced by each stage and assess its representations with linear property probes on Matbench~\citep{Matbench} and bidirectional retrieval across six tasks from three separate data releases. We further ablate every stage-presence combination, isolating how MLM, potential alignment, and textual alignment interact. Our main contributions are:

\begin{itemize}
    \item \textbf{One backbone, two complementary encoders.}
    CheMatE-M-base (MLM and Orb-v3 alignment) ranks first among fifteen frozen text encoders on Matbench linear probes (mean rank 1.86, compared with 13.71 before Orb-v3 alignment), also when external baselines receive raw CIF inputs. CheMatE-M-contrastive (all three stages) embeds Mat2Seq crystals and natural-language descriptions in one backbone, with no graph encoder, adapter, or projection at inference. It ranks first on all six retrieval tasks when all encoders receive Mat2Seq inputs.

    \item \textbf{Alignment to a frozen interatomic potential without labels.}
    Contrastive alignment to frozen Orb-v3 representations improves all seven Matbench regression tasks and raises mean $R^2$ from 0.311 to 0.494. No energies, forces, or property labels enter the objective.

    \item \textbf{A controlled decomposition of training signals.}
    Stage-presence ablations show that MLM has no effect in isolation but strengthens the text alignment that follows it. For retrieval, MLM and Orb alignment each help more when the other is present. Text alignment gives large retrieval gains but lowers four of the seven property tasks.
\end{itemize}

\section{Methods}

We build a single materials text encoder through three sequential training stages applied to the same ModernBERT backbone. The stages introduce materials domain syntax (MLM), atomistic supervision (Orb-v3 alignment), and structure-to-language alignment (CL), respectively. All auxiliary components used during training, including the MLM head, Orb-v3 teacher, and alignment projection, are discarded after use, leaving an ordinary ModernBERT encoder at inference.

\subsection{Datasets}
The three training stages draw on complementary data sources. Stage 1 mixes materials-science prose from the BASF peS2o chemistry release~\citep{soldaini_pes2o_2023,HF-dolma-pes2o-chemistry} with structures from the CrystaLLM CIF collection~\citep{antunes_crystal_2024} at an 85:15 token-budget ratio (231.6M prose, 40.9M Mat2Seq tokens); across all three stages, the structures are serialized with the official Mat2Seq implementation~\citep{Mat2Seq}. Stage 2 uses the same CrystaLLM CIF collection, pairing 321,162 Mat2Seq sequences with the corresponding mean-pooled atom representation produced by the frozen Orb-v3 teacher~\citep{Orb-v3}. Stage 3 uses TextEdge~\citep{LLM-Prop}, pairing each record's Mat2Seq sequence with its natural-language description. Dataset construction details are in Appendix~\ref{appendix:datasets}.
Stages 1 and 2 intentionally operate on the same set of 321,162 Mat2Seq-serialized structures, allowing the Orb-alignment stage to build directly on the structural corpus introduced during MLM. We additionally note that the specific Orb-v3 teacher used here was pretrained on the AIMD subset of OMat24~\citep{Orb-v3,OMat24}. Because this externally pretrained teacher was not matched at the record level against our evaluation suite, exact teacher-side exposure to evaluation structures cannot be ruled out. The CrystaLLM collection used in Stages 1 and 2 also includes Materials Project structures, so the encoder may have seen some Matbench structures, although never their labels.
A summary of the training data composition is displayed in Table~\ref{tab:training_data}. 

\begin{table}[t]
\centering
\caption{Training data for the three stages. All structures are serialized with the official Mat2Seq implementation from \citet{Mat2Seq}. Stages 1 and 2 use the same 321,162 CrystaLLM structures.}
\label{tab:training_data}
\begin{tabular}{llll}
\toprule
Stage & Source & Pairing / content & Size \\
\midrule
1: MLM & BASF peS2o (materials science) & prose & 231.6M tokens \\
 & CrystaLLM CIF collection & Mat2Seq serializations & 40.9M tokens \\
2: Orb-v3 & CrystaLLM CIF collection & Mat2Seq $\leftrightarrow$ Orb-v3 embedding & 321,162 pairs \\
3: CL & TextEdge & Mat2Seq $\leftrightarrow$ description & 144,576 pairs$^{a}$ \\
\bottomrule
\end{tabular}

\vspace{3pt}
\begin{minipage}{\linewidth}
\raggedright\footnotesize
$^{a}$Split into 124,780 training, 9,926 validation and 9,870 test pairs.
\end{minipage}
\end{table}

\subsection{Shared encoder and contrastive objective}
 
For an input sequence $x=(x_1,\ldots,x_L)$, let $\mathbf{f}_\theta(x)_j\in\mathbb{R}^{768}$
denote the final hidden state at position $j$. We obtain a padding-masked mean-pooled
representation and its normalized form as
\begin{equation}
\mathbf{h}_\theta(x)=\frac{\sum_{j=1}^{L}m_j\,\mathbf{f}_\theta(x)_j}{\sum_{j=1}^{L}m_j},
\qquad
\widehat{\mathbf{h}}_\theta(x)=\frac{\mathbf{h}_\theta(x)}{\lVert\mathbf{h}_\theta(x)\rVert_2},
\label{eq:encoder-representation}
\end{equation}
\begin{wrapfigure}[10]{r}{0.34\textwidth}
\vspace{-12pt}
\centering
\begin{tikzpicture}[sk,x=0.36cm,y=0.36cm]
  \node[anchor=south,inner sep=0pt,font=\scriptsize\bfseries] at (2.6,4.85)
       {in-batch similarities $\mathbf{u}_i^{\!\top}\mathbf{v}_k/\tau$};
  \foreach \r in {1,...,4}{\foreach \c in {1,...,4}{
     \ifnum\r=\c \def\fc{cpos!55}\else \def\fc{gray!13}\fi
     \fill[\fc] (\c-1,4-\r) rectangle ++(1,1);}}
  \draw[gray!35,line width=0.4pt] (0,0) rectangle (4,4);
  \foreach \i in {1,...,4}{
     \node[left=-1pt,font=\scriptsize] at (0,4.5-\i) {$\mathbf{u}_{\i}$};
     \node[above=-1.5pt,font=\scriptsize] at (\i-0.5,4) {$\mathbf{v}_{\i}$};}
  \draw[crow,line width=1pt,rounded corners=1pt] (0,2) rectangle (4,3);
  \draw[skarrow,crow] (4.15,2.5) -- (4.9,2.5)
       node[right,font=\scriptsize,text=crow,inner sep=1pt] {$\ell_\tau(U,V)$: row};
  \draw[ccol,line width=1pt,rounded corners=1pt] (2,0) rectangle (3,4);
  \draw[skarrow,ccol] (2.5,-0.15) -- (2.5,-0.85)
       node[below,font=\scriptsize,text=ccol,inner sep=1pt] {$\ell_\tau(V,U)$: column};
  \draw[cpos,line width=0.5pt] (3.75,0.5) -- (4.9,0.5)
       node[right,font=\scriptsize,text=cpos,inner sep=1pt] {positive pairs};
\end{tikzpicture}
\vspace{-6pt}
\end{wrapfigure}
\noindent where $m_j\in\{0,1\}$ is zero only at padded positions. The normalized embedding
$\widehat{\mathbf{h}}_\theta$ is the representation used for retrieval. Stages~2 and~3
use the same symmetric in-batch contrastive (InfoNCE) objective. For a batch of $N$ pairs
with normalized representations $U=\{\mathbf{u}_i\}_{i=1}^{N}$ and
$V=\{\mathbf{v}_i\}_{i=1}^{N}$, every $\mathbf{u}_i$ is scored against every
$\mathbf{v}_k$: the \cpos{diagonal} entries are the matched pairs and all other entries act
as in-batch negatives. The \crow{first term} below normalizes each \crow{row}, retrieving the
matching $\mathbf{v}_i$ for each $\mathbf{u}_i$; the \ccol{second} normalizes each
\ccol{column}, the reverse direction. We define
\begin{equation}
\crow{\ell_\tau(U,V)}=-\frac{1}{N}\sum_{i=1}^{N}\log
\frac{\exp(\cpos{\mathbf{u}_i^{\top}\mathbf{v}_i}/\tau)}{\sum_{k=1}^{N}\exp(\mathbf{u}_i^{\top}\mathbf{v}_k/\tau)},
\qquad
\mathcal{L}_{\mathrm{sym}}=\tfrac{1}{2}\big[\crow{\ell_\tau(U,V)}+\ccol{\ell_\tau(V,U)}\big],
\label{eq:symmetric-contrastive}
\end{equation}
where $\tau$ is a fixed temperature. The two contrastive stages differ only in how $U$ and
$V$ are constructed and in the value of $\tau$.
 
\subsection{Stage 1: materials MLM}
 
Starting from ModernBERT-base parameters $\theta_0$, we continue MLM training on an 85:15
token-budget mixture of materials-science prose and Mat2Seq crystal serializations. Mat2Seq
provides a deterministic representation that is invariant across equivalent periodic and
SE(3) descriptions of the same crystal, while reducing tokenized input length by 74.35\%
relative to CIF across the evaluated datasets (Appendix~\ref{sec:si_token_efficiency}).
 
\begin{wrapfigure}[9]{r}{0.36\textwidth}
\vspace{-12pt}
\centering
\begin{tikzpicture}[sk]
  \node[anchor=west,font=\scriptsize\bfseries] at (-0.05,1.35) {masked set $\cmask{\mathcal{M}}$};
  \node[anchor=west,font=\scriptsize\itshape,text=gray] at (-0.05,0.75) {prose};
  \node[tok=cM,anchor=west] (p1) at (1.05,0.75) {cubic};
  \node[mtok,right=1.2pt of p1] (p2) {[M]};
  \node[tok=cM,right=1.2pt of p2] (p3) {structure};
  \node[anchor=west,font=\scriptsize\itshape,text=gray] at (-0.05,0) {Mat2Seq};
  \node[dtok,anchor=west] (s1) at (1.05,0) {Ti4+};
  \node[mtok,right=1.2pt of s1] (s2) {[M]};
  \node[mtok,right=0.6pt of s2] (s3) {[M]};
  \node[mtok,right=0.6pt of s3] (s4) {[M]};
  \node[dtok,right=1.2pt of s4] (s5) {0.00};
  \draw[decorate,decoration={brace,mirror,amplitude=2.5pt},cmask,line width=0.5pt]
       ($(s2.south west)+(0,-0.03)$) -- ($(s4.south east)+(0,-0.03)$)
       node[midway,below=2.5pt,font=\scriptsize,text=cmask,align=center]
       {one value $\rightarrow$ several sub-tokens,\\[-2pt]masked together as one span};
  \node[font=\scriptsize,text=gray,anchor=west] at (-0.05,-1.05)
       {grammar labels: never in $\cmask{\mathcal{M}}$};
\end{tikzpicture}
\vspace{-8pt}
\end{wrapfigure}
 
We use mask-only corruption: every selected position is replaced by the mask token. In prose, individual tokens are selected; in Mat2Seq, multi-token crystallographic quantities, including numerical values, site counts, and space-group symbols, are selected as coherent groups, so the \cmask{masked set $\mathcal{M}$} is a union of complete spans. Fixed structural grammar labels are never selected as prediction targets. Given the corrupted sequence $\tilde{x}$, the backbone and a \cdisc{language-modeling head $g_\phi$} are trained with

\begin{equation}
\mathcal{L}_{\mathrm{MLM}}(\theta,\phi)
= -\frac{1}{|\cmask{\mathcal{M}}|}\sum_{j\in\cmask{\mathcal{M}}}
\log p_{\theta,\phi}\!\left(x_j \mid \tilde{x}\right),
\qquad
p_{\theta,\phi}(x_j \mid\tilde{x}) = \operatorname{softmax}\!\big(\cdisc{g_\phi}(\mathbf{f}_\theta(\tilde{x})_j)\big)_{x_j}
\label{eq:mlm}
\end{equation}
After training, \cdisc{$g_\phi$ is discarded} and the resulting backbone parameters are
denoted by $\theta_1$.
 
\subsection{Stage 2: physics-teacher alignment using Orb-v3}
 
Stage~2 transfers atomistic information from a frozen Orb-v3 universal machine-learned interatomic potential. For crystal $s_i$, let $q(s_i)$ denote its Mat2Seq serialization and let $\{\cteach{\mathbf{g}_{ik}}\}_{k=1}^{n_i}\subset\mathbb{R}^{256}$ denote the final Orb-v3 (\texttt{orb\_v3\_conservative\_inf\_omat}) atom representations. The \cpos{student} and \cteach{teacher} embeddings are

\begin{equation}
\cpos{\mathbf{u}_i}=\operatorname{norm}\big(\cdisc{P_\psi}\,\mathbf{h}_{\theta}(q(s_i))\big),
\qquad
\cteach{\mathbf{v}_i}=\operatorname{norm}\Big(\cteach{\operatorname{sg}}\Big[\frac{1}{n_i}\sum_{k=1}^{n_i}\cteach{\mathbf{g}_{ik}}\Big]\Big),
\label{eq:orb-alignment}
\end{equation}

\begin{wrapfigure}[9]{r}{0.34\textwidth}
\vspace{-12pt}
\centering
\begin{tikzpicture}[sk,x=0.6cm,y=0.62cm]
  \node[dtok,font=\scriptsize] (q) at (1.25,0) {$q(s_i)$};
  \node[draw=cpos,fill=cpos!12,rounded corners=1.5pt,inner sep=2pt,font=\scriptsize] (h) at (1.25,1.15)
       {$\mathbf{h}_\theta$};
  \node[draw=cdisc!70,dash pattern=on 2pt off 1.4pt,fill=gray!7,rounded corners=1.5pt,inner sep=2pt,
        font=\scriptsize,text=cdisc] (P) at (1.25,2.25) {$P_\psi$};
  \node[circle,fill=cpos,inner sep=1.6pt,label={[font=\scriptsize,text=cpos]left:$\mathbf{u}_i$}] (u) at (1.25,3.3) {};
  \draw[skarrow] (q) -- (h) node[midway,left,font=\scriptsize,text=gray] {pool};
  \draw[skarrow] (h) -- (P) node[midway,left,font=\scriptsize,text=gray] {$768$};
  \draw[skarrow] (P) -- (u) node[midway,left,font=\scriptsize,text=gray] {$256$};
  \begin{scope}[shift={(5.0,-0.4)},x={(0.62cm,0cm)},y={(0cm,0.62cm)},z={(0.24cm,0.17cm)}]
    \draw[gray!55,line width=0.35pt,dash pattern=on 1pt off 0.8pt]
      (-0.5,-0.5,0.5)--(0.5,-0.5,0.5) (-0.5,-0.5,0.5)--(-0.5,0.5,0.5) (-0.5,-0.5,0.5)--(-0.5,-0.5,-0.5);
    \shade[ball color=cteach!80] (-0.5,-0.5,0.5) circle[radius=0.055cm];
    \foreach \p in {(0,0,0.5),(-0.5,0,0),(0,-0.5,0)}{\shade[ball color=gray!25] \p circle[radius=0.04cm];}
    \foreach \p in {(0.5,-0.5,0.5),(-0.5,0.5,0.5),(0.5,0.5,0.5)}{\shade[ball color=cteach!80] \p circle[radius=0.055cm];}
    \shade[ball color=cteach!45] (0,0,0) circle[radius=0.07cm];
    \foreach \p in {(0.5,0,0),(0,0.5,0),(0,0,-0.5)}{\shade[ball color=gray!25] \p circle[radius=0.04cm];}
    \draw[gray!75!black,line width=0.45pt,line join=round]
      (-0.5,-0.5,-0.5)--(0.5,-0.5,-0.5)--(0.5,0.5,-0.5)--(-0.5,0.5,-0.5)--cycle
      (0.5,-0.5,-0.5)--(0.5,-0.5,0.5)--(0.5,0.5,0.5)--(-0.5,0.5,0.5)--(-0.5,0.5,-0.5)
      (0.5,0.5,-0.5)--(0.5,0.5,0.5);
    \foreach \p in {(-0.5,-0.5,-0.5),(0.5,-0.5,-0.5),(0.5,0.5,-0.5),(-0.5,0.5,-0.5)}{
      \shade[ball color=cteach!80] \p circle[radius=0.055cm];}
  \end{scope}
  \node[font=\scriptsize,text=cteach,anchor=west] at (5.85,-0.3) {$\{\mathbf{g}_{ik}\}$};
  \node[draw=cteach,fill=cteach!10,rounded corners=1.5pt,inner sep=2pt,font=\scriptsize,text=cteach!80!black]
       (mean) at (5.1,1.15) {$\frac{1}{n_i}\sum_k$};
  \node[draw=cteach,fill=white,rounded corners=1.5pt,inner sep=2pt,font=\scriptsize,text=cteach!80!black]
       (sg) at (5.1,2.25) {$\operatorname{sg}$};
  \node[circle,fill=cteach,inner sep=1.6pt,label={[font=\scriptsize,text=cteach]right:$\mathbf{v}_i$}] (v) at (5.1,3.3) {};
  \draw[skarrow] (5.1,0.42) -- (mean);
  \draw[skarrow] (mean) -- (sg);
  \draw[skarrow] (sg) -- (v);
  \draw[densely dotted,line width=0.7pt] (u) -- (v)
       node[midway,above=1pt,font=\scriptsize] {$\mathcal{L}_{\mathrm{sym}},\ \tau{=}0.2$};
  \node[font=\scriptsize\itshape,text=cpos] at (1.25,-1.4) {student};
  \node[font=\scriptsize\itshape,text=cteach] at (5.1,-1.4) {frozen Orb-v3};
\end{tikzpicture}
\vspace{-4pt}
\end{wrapfigure}

\noindent where \cdisc{$P_\psi:\mathbb{R}^{768}\rightarrow\mathbb{R}^{256}$} is a learned linear projection, $\theta$ is initialized at $\theta_1$, $\operatorname{norm}$ denotes $\ell_2$ normalization, and \cteach{$\operatorname{sg}$} denotes stop-gradient. We optimize the ModernBERT parameters and $P_\psi$ with $\mathcal{L}_{\mathrm{sym}}$ at temperature $\tau=0.2$, while Orb-v3 remains frozen. Neither the energy nor force predictions of Orb-v3 are used, and no property label enters the objective. After alignment, \cdisc{$P_\psi$ is discarded} and only the updated ModernBERT backbone, denoted by $\theta_2$, is retained; therefore, any atomistic information available downstream must have been transferred into the backbone representation itself.
 
\subsection{Stage 3: crystal-text alignment}
 
Stage~3 constructs a shared retrieval space from paired crystals and natural-language descriptions. For each pair $(s_i,\ctext{t_i})$, both modalities pass through the \cpos{same encoder} and are represented as

\begin{equation}
\cpos{\mathbf{u}_i}=\widehat{\mathbf{h}}_{\theta}\big(q(s_i)\big),
\qquad
\ctext{\mathbf{v}_i}=\widehat{\mathbf{h}}_{\theta}\big(\ctext{t_i}\big).
\label{eq:projection-free-alignment}
\end{equation}

\begin{wrapfigure}[8]{r}{0.34\textwidth}
\vspace{-12pt}
\centering
\begin{tikzpicture}[sk,x=0.6cm,y=0.62cm]
  \node[dtok,font=\scriptsize] (q) at (1.25,0) {$q(s_i)$};
  \node[dtok,font=\fontsize{6.5}{7.5}\selectfont,text width=2.15cm,align=flush left,inner xsep=2.5pt] (t) at (5.1,-0.12)
       {\hyphenpenalty=10000\exhyphenpenalty=10000 $\ctext{t_i}$: ``SrTiO$_3$ crystallizes in the cubic perovskite structure\,\ldots''};
  \node[font=\scriptsize\itshape,text=gray,below=1pt of q] {Mat2Seq};
  \node[font=\scriptsize\itshape,text=ctext,below=1pt of t] {text description};
  \node[draw=cpos,fill=cpos!12,rounded corners=1.5pt,inner sep=2.5pt,font=\scriptsize,
        minimum width=4.6cm] (enc) at (3.175,1.25) {$\widehat{\mathbf{h}}_\theta$ \ (one shared encoder)};
  \draw[skarrow] (q) -- (q|-enc.south);
  \draw[skarrow] (t) -- (t|-enc.south);
  \node[circle,fill=cpos,inner sep=1.6pt,label={[font=\scriptsize,text=cpos]left:$\mathbf{u}_i$}] (u) at (1.25,2.85) {};
  \node[circle,fill=ctext,inner sep=1.6pt,label={[font=\scriptsize,text=ctext]right:$\mathbf{v}_i$}] (v) at (5.1,2.85) {};
  \draw[skarrow] (q|-enc.north) -- (u);
  \draw[skarrow] (t|-enc.north) -- (v);
  \node[font=\scriptsize,text=cdisc,align=center] at (3.175,2.2) {no projection};
  \draw[densely dotted,line width=0.7pt] (u) -- (v)
       node[midway,above=1pt,font=\scriptsize] {$\mathcal{L}_{\mathrm{sym}},\ \tau{=}0.07$};
\end{tikzpicture}
\vspace{-6pt}
\end{wrapfigure}

\noindent The 768-dimensional backbone representations are optimized directly with $\mathcal{L}_{\mathrm{sym}}$ at temperature $\tau=0.07$, and $\theta$ is initialized at $\theta_2$. Unlike Stage~2, this stage introduces \cdisc{no projection head}, so the space optimized for retrieval is the backbone representation space itself: the same weights embed both the \cpos{structure} and its \ctext{description}. The resulting parameters $\theta_3$ define the final model, which embeds either a Mat2Seq structure or a natural-language description without a graph encoder, adapter, or projection at inference.
 
\subsection{Model lineage and controlled ablation}

\begin{wrapfigure}[12]{r}{0.34\textwidth}
\vspace{-10pt}
\centering
\begin{tikzpicture}[sk]
  \foreach \n/\x/\y in {B/0/0, M/-1.45/0.95, O/0/0.95, C/1.45/0.95,
                        MO/-1.45/1.9, MC/0/1.9, OC/1.45/1.9, MOC/0/2.85}{
    \coordinate (\n) at (\x,\y);}
  \tikzset{e/.style={draw=#1!45,line width=0.6pt,shorten <=5pt,shorten >=5pt},
           lin/.style={draw=#1,line width=1.6pt,shorten <=5pt,shorten >=5pt,
                       -{Stealth[length=4pt,width=4pt]}}}
  \draw[e=cO] (B)--(O);  \draw[e=cC] (B)--(C);
  \draw[e=cC] (M)--(MC); \draw[e=cM] (O)--(MO); \draw[e=cC] (O)--(OC);
  \draw[e=cM] (C)--(MC); \draw[e=cO] (C)--(OC);
  \draw[e=cO] (MC)--(MOC); \draw[e=cM] (OC)--(MOC);
  \draw[lin=cM] (B)--(M); \draw[lin=cO] (M)--(MO); \draw[lin=cC] (MO)--(MOC);
  \cfgchip{(B)}{0}{0}{0}   \cfgchip{(M)}{1}{0}{0}  \cfgchip{(O)}{0}{1}{0}  \cfgchip{(C)}{0}{0}{1}
  \cfgchip{(MO)}{1}{1}{0}  \cfgchip{(MC)}{1}{0}{1} \cfgchip{(OC)}{0}{1}{1} \cfgchip{(MOC)}{1}{1}{1}
  \node[font=\scriptsize,anchor=north] at ($(B)+(0,-0.16)$) {$\theta_0$ Base};
  \node[font=\scriptsize,anchor=north] at ($(M)+(0,-0.16)$) {$\theta_1$};
  \node[font=\scriptsize,anchor=south] at ($(MO)+(0,0.16)$) {$\theta_2$};
  \node[font=\scriptsize\bfseries,anchor=south] at ($(MOC)+(0,0.16)$) {$\theta_3$ CheMatE-M};
  \begin{scope}[shift={(-1.75,-0.95)}]
    \foreach \col/\lab [count=\i] in {cM/MLM,cO/Orb,cC/CL}{
      \fill[\col,rounded corners=0.6pt] ({(\i-1)*0.95},-0.09) rectangle ++(0.18,0.18);
      \node[font=\scriptsize,anchor=west,inner sep=1.5pt] at ({(\i-1)*0.95+0.18},0) {\lab};}
    \draw[line width=1.6pt] (2.95,0)--(3.35,0);
    \node[font=\scriptsize,anchor=west,inner sep=1.5pt] at (3.35,0) {lineage};
  \end{scope}
\end{tikzpicture}
\vspace{-6pt}
\end{wrapfigure}

The \textbf{main lineage} contains four frozen checkpoints: ModernBERT-base ($\theta_0$), Base + \cM{MLM} ($\theta_1$), Base + \cM{MLM} + \cO{Orb} ($\theta_2$, CheMatE-M-base), and Base + \cM{MLM} + \cO{Orb} + \cC{CL} ($\theta_3$, CheMatE-M-contrastive). Comparisons between adjacent checkpoints measure the incremental effect of adding each stage within this fixed lineage. To examine interactions between the stages, we additionally train every stage-presence combination, i.e.\ all eight corners of the lattice: Base, Base + \cM{MLM}, Base + \cO{Orb}, Base + \cM{MLM} + \cO{Orb}, Base + \cC{CL}, Base + \cM{MLM} + \cC{CL}, Base + \cO{Orb} + \cC{CL}, and Base + \cM{MLM} + \cO{Orb} + \cC{CL}. Whenever multiple stages are enabled, their order remains \cM{MLM} $\rightarrow$ \cO{Orb} $\rightarrow$ \cC{CL}, and each stage retains the same dataset, objective, and optimization recipe. Each edge of the lattice adds exactly one stage, so this controlled design tests whether a stage acts independently or depends on the training context established by the other stages.
 
\subsection{Evaluation}
\label{sec:evaluation}
 
We evaluate our models on multiple retrieval tasks and property prediction tasks.
 
\paragraph{Retrieval.}
Our retrieval suite covers MatBind~\citep{MatBind}, two structure-to-narrative tasks
constructed from the Materials Project~\citep{materialproject} and JARVIS~\citep{jarvis}
subsets of GPT-Narratives-for-Materials~\citep{park2024narratives}, and three
cross-representation tasks derived from MatText~\citep{MatText}. We denote the two
structure-to-narrative tasks as CLaC-MP and CLaC-JARVIS because they adopt the fixed
1,024-candidate retrieval setting introduced by CLaC~\citep{CLaC}. The MatText tasks pair
Mat2Seq with SLICES, CIF-P1, or local-environment representations of the same material. We group the six tasks into structure–text retrieval (MatBind, CLaC-MP, and CLaC-JARVIS) and retrieval across structural representations (the three MatText tasks).
Our checkpoints use padding-masked mean pooling and external encoders retain their native pooling, prefixes, and adapters. Embeddings are $\ell_2$-normalized and compared by cosine similarity. For each query $q$,
all candidates in the pool are ranked, and $\cpos{r_q}$ denotes the rank of its
\cpos{true partner}; partners ranked below the top-10 cutoff contribute zero. We report
bidirectional MRR@10, the mean over both retrieval directions:
\begin{equation}
\mathrm{MRR@10}=\frac{1}{|Q|}\sum_{q\in Q}\frac{\mathbf{1}[\cpos{r_q}\le 10]}{\cpos{r_q}},
\qquad
\mathrm{MRR@10}_{\mathrm{bi}}=\tfrac12\big[\mathrm{MRR@10}_{s\rightarrow t}+\mathrm{MRR@10}_{t\rightarrow s}\big].
\label{eq:mrr}
\end{equation}

\paragraph{Matbench linear probe.}
We evaluate materials-property representations using Matbench v0.1, retaining all nine
tasks with periodic crystal-structure inputs: eight regression tasks and the
\texttt{is\_metal} classification task. Seven regression tasks are included in the
aggregate analysis, with JDFT2D reported separately in the appendix~\citep{Matbench}. Each
crystal structure is converted into Mat2Seq~\citep{Mat2Seq}. To isolate representation
quality from pooling and context-length differences, every encoder receives the same deterministically
truncated 512-token input and uses padding-masked mean pooling, without normalization. Models are frozen throughout evaluation. Only a task-specific
linear layer is optimized: $\mathrm{Linear}(d,1)$ for regression and $\mathrm{Linear}(d,2)$
for classification. These scores thus measure what a frozen representation encodes linearly.

Phonons and JDFT2D are the two smallest Matbench tasks (1,265 and 636 materials). Their small training folds allow only about 450 and 240 optimizer steps within the 30-epoch limit, too few for the probe to reach targets on the scale of hundreds, so it does not converge on raw targets. For these two tasks only, the probe is trained on targets z-scored with the mean and standard deviation of the inner training split, and predictions are mapped back to original units for scoring.

\paragraph{Retrieval significance analysis.}
For each retrieval task, the paired query is treated as the statistical unit, with the two
retrieval directions averaged within each block. The numerical winner is compared with
each of the remaining models using a two-sided paired randomization test with 100,000
permutations~\citep{smucker2007irtests}. We estimate 95\% confidence intervals for the
mean paired difference using 10,000 paired percentile-bootstrap resamples. The resulting
$p$-values are adjusted jointly within each task using the Holm
procedure~\citep{holm1979sequential}.

\paragraph{Regression significance analysis.}
For each Matbench regression task, every model yields ten $R^2$ values corresponding to the same ten seeds. Task-level differences are analyzed using Tukey's honestly significant difference procedure over these seed-level scores~\citep{TukeyHSD}. At $\alpha=0.05$, the task-specific best group is defined as the numerical winner together with all models for which the Tukey comparison against that winner does not reject equal mean performance, following the protocol of \citet{ash_practically_2025}.

\paragraph{Aggregate rank analysis.}
Following \citet{Demsar}, models are ranked within each task $t$ by their unrounded score
$s_t(m)$ (bidirectional MRR@10 for retrieval, mean $R^2$ for Matbench), with rank~1 for the
best model and average ranks assigned to ties. The aggregate score of model $m$ is its mean
rank over the $T$ tasks,
\begin{equation}
\bar{r}(m)=\frac{1}{T}\sum_{t=1}^{T}\operatorname{rank}_t(m),
\label{eq:mean-rank}
\end{equation}
computed separately over the six retrieval tasks ($k=19$ encoders) and the seven Matbench
regression tasks ($k=15$). We test the null hypothesis of equal mean ranks using the Friedman test~\citep{FriedmanTest}, followed by Nemenyi post-hoc
comparisons~\citep{nemenyi1963distribution} with critical difference
\begin{equation}
\mathrm{CD}=q_\alpha\sqrt{\frac{k(k+1)}{6T}},
\label{eq:cd}
\end{equation}
where $q_\alpha$ is the critical value of the studentized range statistic divided by
$\sqrt{2}$ at $\alpha=0.05$. Models whose mean rank lies within one CD of the best-ranked
model form the aggregate best group, visualized in critical-difference
diagrams~\citep{Demsar} (Appendix~\ref{sec:si_stats}).

\section{Results}

\subsection{Contribution of individual training stages}
\label{sec:stage_results}

\begin{figure}[H]
    \centering
    \includegraphics[width=\linewidth, trim=0 17.2 0 0, clip]{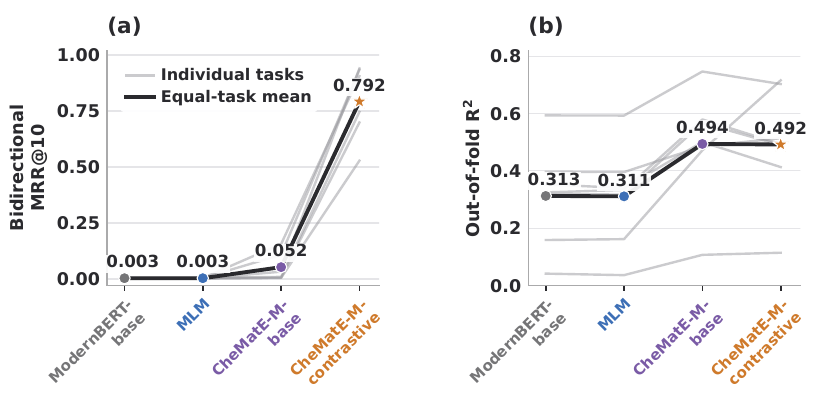}
    \caption{Effect of training stages on (a) retrieval and (b) property
    prediction. Grey lines represent individual tasks, and the dark line
    connects the equally weighted mean across six retrieval tasks and seven
    Matbench regression tasks. Markers identify the four encoder checkpoints:
    ModernBERT-base, MLM (Base + MLM), CheMatE-M-base after Orb alignment, and
    CheMatE-M-contrastive after contrastive text alignment. Retrieval is measured
    by bidirectional MRR@10. Property prediction is measured by out-of-fold
    $R^2$ using frozen encoders and trained linear probes. Task means are
    descriptive averages.}
\label{fig:stage-ablations}
\end{figure}

To isolate the effect of each training stage, we first follow the main lineage and add one stage at a time (Figure~\ref{fig:stage-ablations}). We then compare every combination of the three stages (Table~\ref{tab:stage-interaction}).

Figure~\ref{fig:stage-ablations} shows that the two task families respond to different stages. Training with MLM alone does not change downstream performance. Mean retrieval MRR@10 stays at 0.003, mean regression $R^2$ goes from 0.313 to 0.311, and no single task changes by more than 0.001 MRR@10 or 0.013 $R^2$ (Figures~\ref{fig:si_regression_stages}a and~\ref{fig:si_retrieval_stages}a). Orb alignment is the stage that matters most for property prediction, as mean $R^2$ rises from 0.311 to 0.494, and all seven Matbench tasks improve, from $+0.071$ on dielectric to $+0.310$ on phonons. This improvement happens even though Stage~2 uses no energies, forces, or property labels. For retrieval, Orb alignment gives only a small gain (mean MRR@10 of 0.052), mostly on CIF-P1 and local environment. Therefore, for retrieval, text alignment is the most important stage. Mean MRR@10 rises to 0.792, and all six tasks improve, so the gain does not come from a single benchmark. For property prediction, text alignment improves some tasks and hurts others. Phonon, band-gap, and dielectric prediction get better, while the two elastic moduli, perovskites, and formation energy drop by 0.04 to 0.09. Mean $R^2$ therefore stays almost the same (0.494 to 0.492). A single backbone thus gives two checkpoints that complement each other: CheMatE-M-base for property prediction and CheMatE-M-contrastive for retrieval.

Taken alone, this result suggests that MLM could be removed, but the stage-presence ablations support the contrary (Table~\ref{tab:stage-interaction}). When MLM comes before text alignment, mean retrieval MRR@10 rises from 0.608 to 0.640 without Orb alignment, and from 0.711 to 0.792 with it. In the full pipeline, MLM improves all six retrieval tasks. The largest gains are on CLaC-MP ($+0.124$), CLaC-JARVIS ($+0.091$), and SLICES ($+0.182$), which depend most on reading materials text and crystal sequences. This is consistent with MLM familiarizing the model with the Mat2Seq format and materials vocabulary, which the later stages can build on. Without MLM, the best pipeline is Base + Orb + CL (mean rank 3.00). With MLM, CheMatE-M-contrastive reaches mean rank 1.00 and is significantly better on every task (Table~\ref{tab:retrieval-results}).

\begin{table}[H]
  \centering
  \caption{\textbf{Interaction between the stages before text alignment.} All four models end with the same Stage~3 text alignment. Rows and columns indicate whether MLM and Orb alignment come before it. Entries give mean bidirectional MRR@10 over the six retrieval tasks, with the mean rank among nineteen encoders in parentheses (Table~\ref{tab:retrieval-results}). The last row and column give the effect of adding each stage.}
  \label{tab:stage-interaction}
  \small
  \begin{tabular}{@{}lccc@{}}
    \toprule
                    & without Orb   & with Orb                         & Orb effect \\
    \midrule
    without MLM     & 0.608 (5.33)  & 0.711 (3.00)                     & $+0.102$ \\
    with MLM        & 0.640 (4.50)  & \textbf{0.792} (\textbf{1.00})   & $+0.152$ \\
    \midrule
    MLM effect      & $+0.031$      & $+0.081$                         & \\
    \bottomrule
  \end{tabular}
\end{table}

\subsection{Comparison with external encoders}
\label{sec:retrieval_results}

\begin{figure*}[b]
\centering
\includegraphics[width=1.\textwidth]{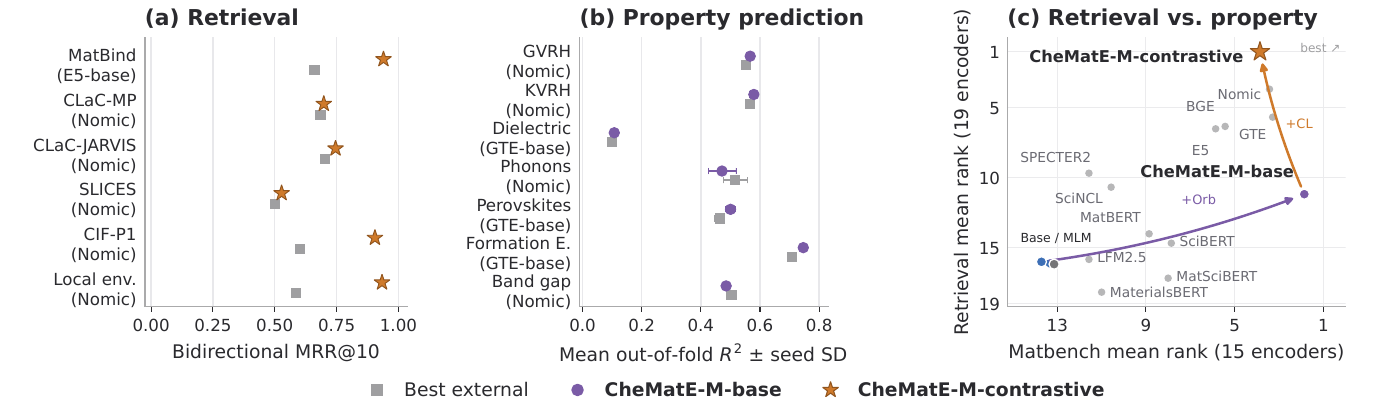}
\caption{
Comparison with external baselines on retrieval and property prediction.
(a) Bidirectional MRR@10 for CheMatE-M-contrastive and the best external
baseline on each retrieval task.
(b) Mean out-of-fold $R^2$ for CheMatE-M-base and the best external
baseline on each Matbench regression task. Error bars show the standard
deviation across ten linear-probe training seeds. The best external
baseline is selected separately for each task and named in parentheses.
(c) Mean retrieval versus Matbench rank for the 15 encoders shared by
both evaluations. Retrieval ranks are calculated among 19 encoders and
Matbench ranks among 15. Lower ranks are better. Arrows indicate the
training lineage.
}
\label{fig:baseline-comparison}
\end{figure*}

We now compare our two main checkpoints with eleven external text encoders. Figure~\ref{fig:baseline-comparison} shows each checkpoint against the best external encoder on each task. Full per-task scores are given in Tables~\ref{tab:matbench-results} and~\ref{tab:retrieval-results}, and the statistical procedures are described in Appendix~\ref{sec:si_stats}.

For retrieval, CheMatE-M-contrastive ranks first on all six tasks (Figure~\ref{fig:baseline-comparison}a). Under Holm-corrected paired randomization tests, it is significantly better than every other encoder on each task ($p_{\mathrm{adj}}\le1.80\times10^{-4}$, Table~\ref{tab:retrieval-results}). The strongest external encoder is Nomic on five tasks and E5-base on MatBind. The size of the lead depends on the task. It is large on MatBind, CIF-P1, and local environment (0.28 to 0.35 MRR@10), and small on the two CLaC narrative tasks and SLICES (0.01 to 0.04). The embedding geometry shows the same picture. On CLaC-JARVIS, CheMatE-M-contrastive mixes the two modalities more and has a larger positive-to-hardest-negative margin (0.027 vs.\ 0.003 for Nomic), while Nomic, GTE-base, and BGE-base keep them in largely separate regions (Appendix~\ref{sec:si_tsne}). The materials-domain BERT models (MatBERT, MatSciBERT, MaterialsBERT) and SciBERT stay close to random retrieval, with MRR@10 below 0.013 on every task. These models are not trained as sentence embedders, and under their native pooling, domain pretraining alone does not give retrieval ability, consistent with the Base + MLM result in Section~\ref{sec:stage_results}. Across tasks, the Nemenyi test is less sensitive. With nineteen encoders and only six tasks, its critical difference is 11.43 ranks, so it separates CheMatE-M-contrastive from only seven encoders (Appendix~\ref{sec:si_cd}). The per-task tests are the more informative comparison here.

The retrieval benchmarks also overlap with the TextEdge training data to different degrees, so they test different levels of generalization. MatBind and CLaC-MP share many structures with TextEdge, so strong results there mainly show matching within familiar structures. CLaC-JARVIS is almost fully disjoint from TextEdge, and we found no exact Mat2Seq overlap for the MatText tasks. These tasks give a cleaner test of transfer. On CLaC-JARVIS, CheMatE-M-contrastive still leads (0.746 vs.\ 0.702 for Nomic), so the alignment carries over to narratives from a different database. On the MatText tasks, which pair Mat2Seq with other structure formats, it leads on CIF-P1 and local environment by more than 0.30, and on SLICES by 0.028.

For property prediction, CheMatE-M-base has the best mean rank on Matbench regression (1.86), ahead of the strongest external encoders GTE-base (3.29) and Nomic (3.43). A checkpoint from our lineage is the numerical winner on every task (Figure~\ref{fig:baseline-comparison}b). CheMatE-M-base leads on GVRH, KVRH, perovskites, and formation energy, and CheMatE-M-contrastive leads on dielectric, phonons, and band gap. Per-task Tukey tests show that the winner is significantly better than every other encoder on phonons, perovskites, and formation energy (Figure~\ref{fig:si_tukey}). On GVRH, KVRH, and band gap, Nomic is the only encoder that is not significantly worse than the winner. On dielectric, the two lineage checkpoints cannot be separated. Across tasks, CheMatE-M-base is significantly better than six encoders (ModernBERT-base, Base + MLM, SciNCL, SPECTER2, MaterialsBERT, and LFM2.5), but several external encoders remain in the Nemenyi best group (Figure~\ref{fig:si_cd}). The main result is therefore the large gain from Orb alignment, not a significant lead over every baseline. The same pattern holds for \texttt{is\_metal} classification, where CheMatE-M-base is best on all three metrics (Table~\ref{tab:matbench-classification}).

Figure~\ref{fig:baseline-comparison}c combines the two evaluations for the fifteen encoders they share. Text alignment moves the model from CheMatE-M-base (retrieval rank 11.17) to first place in retrieval, while its Matbench rank changes only from 1.86 to 3.86. CheMatE-M-contrastive therefore ranks first in retrieval and fourth in property prediction, and it stays in the Nemenyi best group for both. In all of these comparisons, the external encoders receive Mat2Seq inputs, a format they were not trained on. Section~\ref{sec:robustness} tests whether the conclusions still hold when they receive raw CIF files instead.

\subsection{Robustness to input format}
\label{sec:robustness}

All main results give every encoder the same Mat2Seq serialization, truncated to 512 tokens. We chose Mat2Seq because CIF files are much longer. In our evaluation sets, 82.87\% of CIFs exceed 512 tokens, and truncation would remove the atomic positions first, since they appear at the end of the file. Mat2Seq shortens the inputs by 74.35\% on average and brings 90.27\% of structures within the budget (Appendix~\ref{sec:si_token_efficiency}). The external encoders, however, were never trained on Mat2Seq. We therefore evaluate all fifteen encoders of Table~\ref{tab:matbench-results} again, this time on raw CIF files.

In this setting, ModernBERT-base and the external encoders read the CIF directly, while our checkpoints first convert it to Mat2Seq. This conversion is deterministic and uses no labels, so the comparison is between full pipelines that receive the same CIF files. To avoid truncating the CIFs, we sample 1,000 examples per task from structures whose CIF contains at most 512 tokens under the ModernBERT-base tokenizer. Regression uses 800 training and 200 test examples from Matbench fold~0 and reports the mean test $R^2$ of ten linear probes. Retrieval reports bidirectional MRR@10 over 1,000 paired candidates. Table~\ref{tab:robustness-ranks} compares the mean ranks under the two protocols, and per-task scores are given in Appendix~\ref{sec:si_cif_ablation} (Tables~\ref{tab:si_cif_regression} and~\ref{tab:si_cif_retrieval}).

\begin{table}[t]
  \centering
  \caption{\textbf{Mean ranks under the Mat2Seq and CIF-input protocols.} Lower is better. All ranks are computed over the same fifteen encoders, with average ranks for ties. Mat2Seq regression ranks come from Table~\ref{tab:matbench-results}. Mat2Seq retrieval ranks are recomputed from Table~\ref{tab:retrieval-results} over these fifteen encoders. CIF ranks come from Tables~\ref{tab:si_cif_regression} and~\ref{tab:si_cif_retrieval}. Both retrieval columns exclude CIF-P1, which is uninformative for our checkpoints under CIF inputs. With CIF-P1, the CIF retrieval ranks are 2.25 (CheMatE-M-contrastive), 2.50 (Nomic), and 3.00 (GTE-base). Bold marks the best rank in each column. ModernBERT-base, Base + MLM, MatBERT, SciBERT, MatSciBERT, MaterialsBERT, and LFM2.5 are omitted.}
  \label{tab:robustness-ranks}
  \small
  \begin{tabular}{@{}lcccc@{}}
    \toprule
    & \multicolumn{2}{c}{Regression (7 tasks)} & \multicolumn{2}{c}{Retrieval (5 tasks)} \\
    \cmidrule(lr){2-3}\cmidrule(lr){4-5}
    Model & Mat2Seq & CIF & Mat2Seq & CIF \\
    \midrule
    \multicolumn{5}{@{}l}{\textit{CheMatE-M training lineage}} \\
    CheMatE-M-base          & \textbf{1.86} & \textbf{1.71} & 7.60          & 7.40 \\
    CheMatE-M-contrastive   & 3.86          & 3.29          & \textbf{1.00} & 2.40 \\
    \midrule
    \multicolumn{5}{@{}l}{\textit{External baselines}} \\
    GTE-base                & 3.29          & 3.14          & 3.60          & 2.40 \\
    Nomic                   & 3.43          & 4.43          & 2.20          & \textbf{2.00} \\
    BGE-base                & 5.43          & 5.57          & 4.00          & 4.80 \\
    E5-base                 & 5.86          & 8.86          & 4.20          & 4.00 \\
    SciNCL                  & 10.57         & 8.43          & 7.20          & 7.20 \\
    SPECTER2                & 11.57         & 5.29          & 6.20          & 6.00 \\
    \bottomrule
  \end{tabular}
\end{table}

Our property ranking does not depend strongly on the input format. With CIF inputs, CheMatE-M-base again has the best mean rank (1.71, compared with 1.86 under Mat2Seq), and GTE-base is again the strongest external encoder (3.14). CheMatE-M-base beats every external encoder on all seven tasks, with margins from 0.015 on band gap to 0.146 on perovskites. CheMatE-M-contrastive has the highest $R^2$ on five of the seven tasks. Its mean rank (3.29) worsens by a negative $R^2$ on dielectric ($-0.236$, last of fifteen), a task it leads under the main protocol. The gain from Orb alignment therefore does not come from giving the external encoders an unfamiliar format.

For retrieval, the result is mixed. CIF-P1 is not informative under this protocol, because our pipeline converts both sides of each CIF-P1 pair into almost identical Mat2Seq sequences (MRR@10 of 0.9998). We therefore exclude it from the ranks in Table~\ref{tab:robustness-ranks}. On the remaining five tasks, Nomic has the best mean rank (2.00), and CheMatE-M-contrastive and GTE-base tie at 2.40. CheMatE-M-contrastive still leads on MatBind (0.980 vs.\ 0.928 for Nomic) and local environment (0.991 vs.\ 0.704), and it is close to GTE-base on SLICES (0.872 vs.\ 0.876). On the CLaC narrative tasks, Nomic leads by a wide margin (0.904 vs.\ 0.701 on CLaC-MP and 0.931 vs.\ 0.624 on CLaC-JARVIS). This gain appears to come largely from the CIF format, although the different structure subset prevents a clean attribution. Our checkpoints read Mat2Seq under both protocols, and their CLaC scores change little or decrease. Nomic instead rises from 0.685 to 0.904 on CLaC-MP and from 0.702 to 0.931 on CLaC-JARVIS. A likely reason is that CIF headers state the formula, space group, and lattice parameters in plain text, and the narratives mention the same information. CheMatE-M-contrastive ranks first on all six retrieval tasks when all encoders receive Mat2Seq inputs. When external encoders receive CIF inputs, CheMatE-M-contrastive retains its lead on MatBind and local-environment retrieval, while Nomic leads on both CLaC narrative tasks and GTE-base narrowly leads on SLICES.

This comparison has some limits. It covers only structures whose CIF fits within 512 tokens, about 17\% of all records, so it favors small unit cells. The 512-token cap also leaves the 8,192-token context of Nomic and GTE-base unused. Absolute scores are not comparable with Tables~\ref{tab:matbench-results} and~\ref{tab:retrieval-results}, which use different candidate pools and structure sets. Finally, we did not train a version of our pipeline on CIF, so we cannot separate the effect of Mat2Seq from that of the training stages.

\section{Conclusion}
We introduced CheMatE-M, a single text encoder for Mat2Seq crystal structures and natural-language descriptions, trained in three stages on a ModernBERT backbone. Each stage plays a different role. Orb-v3 alignment gives the largest gain in property prediction, even though it uses no energies, forces, or property labels. Text alignment gives the large retrieval gains and places structures and descriptions in a shared space. MLM does not change performance on its own, but it improves the text alignment that follows it. The lineage gives two complementary checkpoints. CheMatE-M-base has the best mean rank on Matbench regression, and this holds when the external encoders receive CIF inputs. With Mat2Seq inputs for all encoders, CheMatE-M-contrastive ranks first on all six retrieval tasks and is significantly better than every other encoder on each task. It also performs well on CLaC-JARVIS and MatText, which have little or no exact overlap with its training data, although public materials datasets often share sources, so no evaluation is fully independent~\citep{CLOUD}. When external encoders receive CIF inputs, CheMatE-M-contrastive still leads on MatBind and local-environment retrieval. Nomic leads on both CLaC tasks, and GTE-base narrowly leads on SLICES. Text alignment also worsens the Matbench rank from 1.86 to 3.86, which shows a tension between property prediction and retrieval.

Future work should look for objectives that keep property information during text alignment. It should also apply the same training to stronger general-purpose encoders and test a version of the pipeline trained on CIF. Such models could support structure-aware literature search and materials retrieval.

\section*{Code and Data Availability}

The full CheMatE-M pipeline is available at
\url{https://github.com/MasterAI-EAM/CheMatE-M}.

The trained encoders, CheMatE-M-base (for property prediction) and CheMatE-M-contrastive (for structure--language retrieval), are released at \url{https://huggingface.co/Master-AI-Lab/CheMatE-M}.

All training and evaluation data come from public releases (peS2o, CrystaLLM, TextEdge, Matbench, MatBind, GPT-Narratives-for-Materials for CLaC, and MatText).

\clearpage

\begin{ack}
\textbf{Author contributions (CRediT).}
Conceptualization: XL, DMS, JG, PS \& TX;
Methodology: XL, DMS \& JG; Software: XL; Resources: PS \& TX; Supervision: PS \& TX; Funding acquisition: PS \& TX; 
Writing – original draft: DMS \& JG; 
Writing – review and editing: DMS, JG, XL, PS \& TX. This work was also partially supported under project ID a131 as part of the Swiss AI Initiative, through a grant from the ETH Domain and computational resources provided by the Swiss National Supercomputing Centre (CSCS) under the Alps infrastructure. DMS and PS also acknowledge support from NCCR Catalysis (grant no. 225147), a National Centre of Competence in Research funded by the Swiss National Science Foundation. D.M.S. was funded by the Swiss National Science Foundation (SNSF) [226509].

\end{ack}

\bibliography{references_zotero,references_manual}
\bibliographystyle{plainnat} 

\clearpage

\appendix

\section{Methods details}
\label{appendix:methods}

\subsection{Datasets}
\label{appendix:datasets}

The MLM corpus combined clean materials-science prose with invariant crystal-structure sequences at an 85:15 token-budget ratio. The prose component was selected using the Materials Science field metadata provided in the BASF peS2o chemistry release~\citep{soldaini_pes2o_2023,HF-dolma-pes2o-chemistry}. Documents were cleaned at paragraph boundaries, deduplicated at both document and chunk levels, and split by document before paragraph-preserving chunking. The structural component originated from the CrystaLLM CIF collection~\citep{antunes_crystal_2024}, which aggregates DFT-relaxed structures from the Materials Project, OQMD, and NOMAD and was subsequently reused by Mat2Seq. We converted the retained CIF structures into invariant one-dimensional sequences using the official Mat2Seq implementation~\citep{Mat2Seq} and selected them according to a fixed token budget. The final MLM corpus contained 231.6 million prose tokens and 40.9 million Mat2Seq tokens.

The Orb-alignment corpus was constructed from the same CrystaLLM-derived structural collection. The released data contain structure identifiers and CIF records. For each retained structure, we regenerated its invariant sequence using the official Mat2Seq implementation~\citep{Mat2Seq} and converted the corresponding CIF into an atomic graph for the frozen Orb-v3 teacher~\citep{Orb-v3}. Following the structural filtering and token-budget selection used for the MLM corpus, this procedure yielded 321,162 matched sequence--structure examples for representation alignment.

Contrastive learning used the TextEdge dataset~\citep{LLM-Prop}. For each sample, we parsed the complete CIF structure supplied by the dataset and serialized the resulting crystal structure using the official Mat2Seq implementation. The generated structure sequence was paired with the natural-language description from the same dataset record.

\subsection{Training details}
\label{appendix:training-details}

The MLM stage was initialized from ModernBERT-base and trained for one epoch on the 85:15 prose/Mat2Seq token mixture with learning rate $1\times10^{-5}$ on four NVIDIA GH200 GPUs. Intermediate checkpoints were exported at steps 540, 1,080, 1,620, and 2,158, and the final step-2,158 checkpoint was used for all subsequent experiments. We selected 15\% of eligible tokens for masking and replaced every selected token with the mask token. Sequences were limited to 8,192 tokens, and batches were packed to about 32,768 tokens per GPU (about 131,072 tokens per optimizer step). The ModernBERT-base tokenizer was used unchanged, with no added tokens.

Orb alignment used the frozen \texttt{orb\_v3\_conservative\_inf\_omat} teacher from \texttt{orb-models==0.7.0}. The ModernBERT backbone and a temporary $768\rightarrow256$ projection were optimized for three epochs with the symmetric contrastive loss at temperature 0.2. Backbone and projection learning rates were $1\times10^{-6}$ and $1\times10^{-4}$, respectively, with layer-wise learning-rate decay of 0.9, 10\% warmup, cosine scheduling, and AdamW weight decay $5\times10^{-4}$. Global batches contained up to 256 structure pairs. The projection was discarded after alignment.

The crystal--text contrastive stage was trained for three epochs with temperature 0.07, AdamW learning rate $2\times10^{-6}$, and weight decay 0.01. Training used four H200 GPUs, each processing at most 16 pairs (at most 64 pairs globally), with the batch size reduced dynamically for long examples under a per-GPU budget of 8,192 tokens. Checkpoint selection used bidirectional validation MRR@10, with the test split excluded from training and model selection.

The Matbench linear probes were trained on frozen, padding-masked mean-pooled embeddings with the Hugging Face Trainer, using AdamW with learning rate $1\times10^{-3}$, batch size 64, mixed-precision (bf16) training, mean-squared-error loss for regression and cross-entropy for \texttt{is\_metal}. Within each official training fold, 10\% of the materials were held out for validation. Each probe was trained for at most 30 epochs with per-epoch validation and early stopping after three epochs without improvement, and the checkpoint with the lowest validation MAE (highest weighted F1 for \texttt{is\_metal}) was retained. The ten probe seeds were 13, 21, 42, 87, 100, 123, 3407, 2024, 2025, and 2026; for fold $f$, the seed $s+f$ was used for probe initialization and the validation split.

\subsection{Auxiliary set-alignment ablation}
\label{sec:si_set_alignment}

We compared the mean-pooled contrastive alignment of Stage~2 with four variants that add an auxiliary set-level contrastive loss (weight 0.3): Deep Sets~\citep{zaheer2017deepsets}, pooling by multi-head attention with one query (PMA), and two ISAB layers with 32 inducing points followed by PMA with one or eight queries~\citep{lee2019settransformer}. Every variant retained the global alignment to the mean Orb-v3 representation. Auxiliary readouts were shared between the frozen Orb-v3 node representations and the projected ModernBERT tokens. All five conditions started from the same MLM checkpoint and were trained for three Stage~2 epochs. Evaluation discarded the projection and auxiliary heads and used masked-mean backbone representations.

This experiment was retrained and evaluated separately, with its own probe seeds and retrieval candidate pools, so conditions are compared with each other rather than with the main tables. All conditions were evaluated with out-of-fold $R^2$ over ten probe seeds on raw targets. We report six regression tasks and omit the two smallest, phonons and JDFT2D: this experiment used raw targets, on which their small training folds do not allow the probes to converge, so their scores are not informative here (Section~\ref{sec:evaluation}). Retrieval uses the same six tasks as the main evaluation. Five pre-specified contrasts were Holm-adjusted within each task.

Deep Sets slightly increased mean retrieval MRR@10 from 0.05942 to 0.06074, with significant gains on MatBind ($+0.0019$), CIF-P1 ($+0.0030$), and local environment ($+0.0022$; $p_{\mathrm{adj}}\approx5\times10^{-5}$) and no significant change on the other three tasks. Its mean $R^2$ across the six regression tasks decreased from 0.4947 to 0.4919. PMA and ISAB--PMA with one and eight queries obtained mean MRR@10 of 0.05115, 0.05215, and 0.05143, and mean $R^2$ of 0.4871, 0.4880, and 0.4859, while requiring approximately 1.44, 2.53, and 2.62 times the training GPU-hours of mean pooling. No variant significantly improved $R^2$ over mean pooling on any of the six tasks. Increased readout complexity therefore did not improve transfer into the backbone in this configuration, and we use mean pooling throughout.
\subsection{Statistical analysis}
\label{sec:si_stats}

Each Matbench regression score is the out-of-fold $R^2$, computed from the pooled predictions of all five folds rather than averaged over folds. We report its mean and sample standard deviation over $n=10$ probe seeds. These standard deviations describe variation between probe-training runs for a fixed encoder. They do not measure variation between independently trained encoders.

Within each Matbench task, we compare the $k=15$ encoders with a one-way ANOVA on the seed-level scores, followed by Tukey's honestly significant difference test over all 105 pairs~\citep{TukeyHSD,ash_practically_2025}. Writing $\bar z_m$ for the seed mean of encoder $m$, equal means of encoders $m$ and $m'$ are rejected when
\begin{equation}
|\bar z_m-\bar z_{m'}|>\mathrm{HSD},
\qquad
\mathrm{HSD}=q_{1-\alpha;k,\nu}\sqrt{\frac{\mathrm{MS}_W}{n}},
\qquad \alpha=0.05,\quad \nu=k(n-1),
\label{eq:si_tukey}
\end{equation}
where $\mathrm{MS}_W$ is the within-encoder mean square and $q_{1-\alpha;k,\nu}$ is the studentized-range quantile. No correction is applied across the seven tasks. Figure~\ref{fig:si_tukey} shows the intervals $\bar z_m\pm\mathrm{HSD}/2$, so two intervals do not overlap if and only if the test rejects equal means for that pair. The test treats probe seeds as independent observations, although all seeds share the same materials and folds, so its conclusions hold for the fixed datasets and encoders. Failing to reject a difference does not establish equivalence.

For retrieval, the statistical unit is a matched material $i$. Its score for encoder $m$ averages the reciprocal ranks of the two retrieval directions, and two encoders $A$ and $B$ are compared through the per-material difference $\Delta_i$:
\begin{equation}
u_{mi}=\frac{1}{2}\left[\frac{\mathbf{1}\{r^{s\to t}_{mi}\le 10\}}{r^{s\to t}_{mi}}+\frac{\mathbf{1}\{r^{t\to s}_{mi}\le 10\}}{r^{t\to s}_{mi}}\right],
\qquad
\Delta_i=u_{Ai}-u_{Bi}.
\label{eq:si_retrieval_unit}
\end{equation}
The mean of $u_{mi}$ over the $N$ materials is the bidirectional MRR@10 of Eq.~\eqref{eq:mrr}. For each task, the numerical winner is compared with each of the other $M=18$ encoders using a two-sided paired sign-randomization test~\citep{smucker2007irtests}. Each of $B=100{,}000$ randomizations draws random signs $\varepsilon_i^{(b)}\in\{-1,+1\}$, and
\begin{equation}
p=\frac{1+\sum_{b=1}^{B}\mathbf{1}\big\{|\bar\Delta^{(b)}|\ge|\bar\Delta|\big\}}{B+1},
\qquad
\bar\Delta^{(b)}=\frac{1}{N}\sum_{i=1}^{N}\varepsilon_i^{(b)}\Delta_i,
\label{eq:si_randomization}
\end{equation}
where $\bar\Delta$ is the observed mean difference. The 18 $p$-values of each task are adjusted with the Holm procedure~\citep{holm1979sequential}. The smallest attainable raw $p$-value is $1/(B+1)\approx1.0\times10^{-5}$. When all 18 comparisons reach it, Holm adjustment gives $p_{\mathrm{adj}}=M/(B+1)=1.80\times10^{-4}$ for each of them. The test assumes that the two models' scores are exchangeable within each material under the null, which shared or related materials may weaken.

For the aggregate analysis, we follow \citet{Demsar}. Encoders are ranked within each task, and the mean ranks $\bar r(m)$ of Eq.~\eqref{eq:mean-rank} are compared with the Friedman statistic~\citep{FriedmanTest}
\begin{equation}
Q=\frac{12T}{k(k+1)}\left[\sum_{m=1}^{k}\bar r(m)^2-\frac{k(k+1)^2}{4}\right],
\label{eq:si_friedman}
\end{equation}
which is compared with a $\chi^2_{k-1}$ distribution. No exact ties occurred, so no tie correction was needed. This gives $Q=73.57$ for regression ($k=15$, $T=7$) and $Q=100.93$ for retrieval ($k=19$, $T=6$). Because only seven regression tasks are available, we also calibrate the regression $Q$ with 100,000 independent within-task permutations of the encoder labels. None exceeded the observed value, giving $p_{\mathrm{MC}}\approx1.0\times10^{-5}$, the resolution limit of this test. Pairwise differences in mean rank are tested with the Nemenyi procedure~\citep{nemenyi1963distribution}, using the critical difference of Eq.~\eqref{eq:cd}. At $\alpha=0.05$ this gives $\mathrm{CD}=8.11$ for regression and $11.43$ for retrieval. The brackets in Figure~\ref{fig:si_cd} connect maximal groups whose rank differences do not exceed the CD. The per-task and aggregate tests use different statistical units and comparison families, so they answer different questions.
\section{Detailed results}
\label{sec:si_results}
\label{sec:si_main_tables}

\subsection{Effect of each training stage}
\label{sec:si_stage_effects}

\begin{figure}[t]
  \centering
  \includegraphics[width=0.9\linewidth]{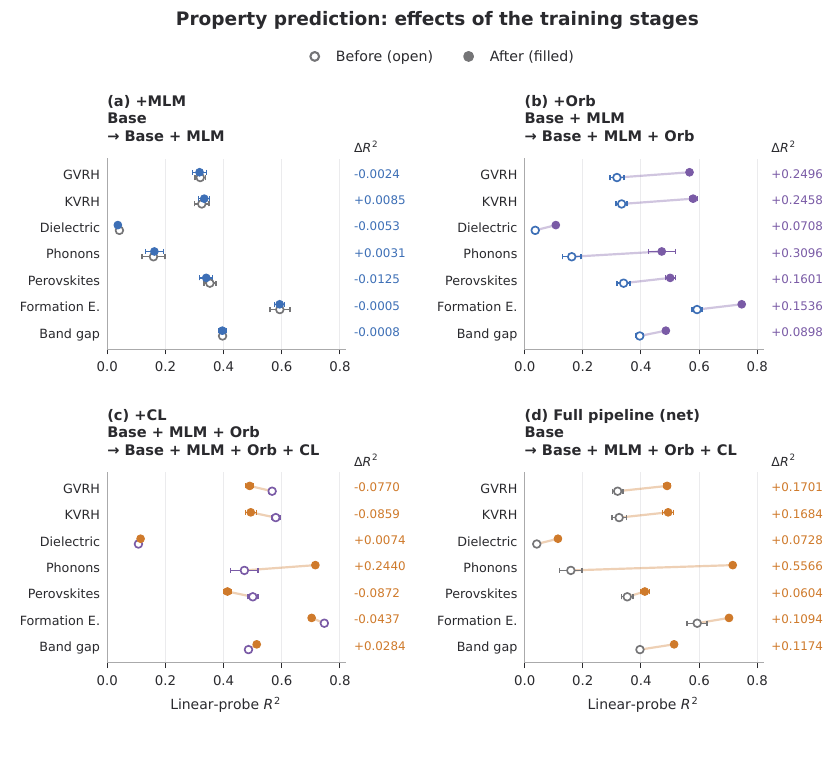}
  \caption{\textbf{Effect of each training stage on Matbench regression.} Panels show the effect of (a) MLM, (b) Orb alignment, (c) contrastive text alignment, and (d) the complete pipeline. Open and filled markers show mean out-of-fold $R^2$ before and after each step; error bars show the sample standard deviation across ten probe seeds. Columns report the signed change in mean $R^2$. Values are from Table~\ref{tab:matbench-results}; Base denotes ModernBERT-base.}
  \label{fig:si_regression_stages}
\end{figure}

\begin{figure}[t]
  \centering
  \includegraphics[width=0.9\linewidth]{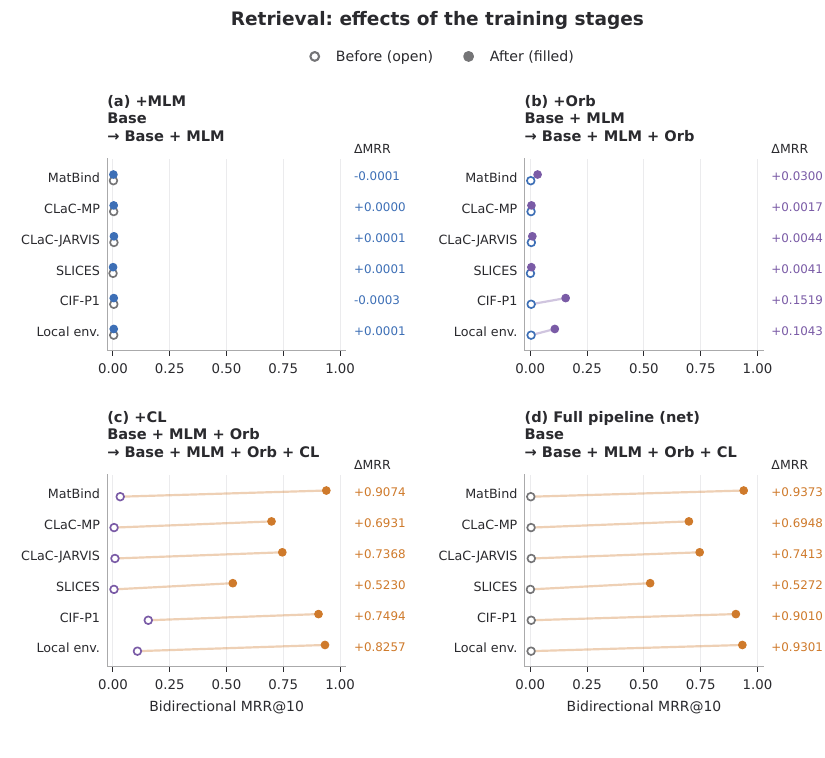}
  \caption{\textbf{Effect of each training stage on retrieval.} Panels show the effect of (a) MLM, (b) Orb alignment, (c) contrastive text alignment, and (d) the complete pipeline. Open and filled markers show bidirectional MRR@10 before and after each step; columns report the signed change. Values are from Table~\ref{tab:retrieval-results}; Base denotes ModernBERT-base.}
  \label{fig:si_retrieval_stages}
\end{figure}

Figures~\ref{fig:si_regression_stages} and~\ref{fig:si_retrieval_stages} break down the lineage results of Figure~\ref{fig:stage-ablations} by task. Each stage has a distinct signature. MLM changes no task appreciably: all retrieval differences are below 0.001 MRR@10 and all regression differences below 0.013 $R^2$, with mixed signs (Figures~\ref{fig:si_regression_stages}a and~\ref{fig:si_retrieval_stages}a). Orb alignment improves all seven Matbench tasks, from $+0.071$ on dielectric to $+0.310$ on phonons (Figure~\ref{fig:si_regression_stages}b). Orb alignment also increases MRR@10 most on CIF-P1 ($+0.152$) and local environment ($+0.104$), followed by MatBind ($+0.030$). The gains on CLaC-MP, CLaC-JARVIS, and SLICES are each below 0.005 (Figure~\ref{fig:si_retrieval_stages}b).

Text alignment produces the large retrieval gains, from $+0.52$ on SLICES to $+0.91$ on MatBind (Figure~\ref{fig:si_retrieval_stages}c), and redistributes property information: phonon prediction improves by a further 0.244 and band gap by 0.028, whereas the two elastic moduli, perovskites, and formation energy decrease by 0.04--0.09 (Figure~\ref{fig:si_regression_stages}c). Over the full pipeline, every task improves relative to ModernBERT-base: regression by $+0.060$ (perovskites) to $+0.557$ (phonons), and retrieval by $+0.53$ (SLICES) to $+0.94$ (MatBind) (panels d). In rank terms (Tables~\ref{tab:matbench-results} and~\ref{tab:retrieval-results}), Orb alignment moves the encoder from a mean rank of 13.71 to first place among fifteen encoders on property prediction, and text alignment moves it from 11.17 to first place among nineteen encoders on retrieval.

\subsection{Property prediction}
\label{sec:si_matbench}

\begin{figure}[t]
  \centering
  \includegraphics[width=\linewidth]{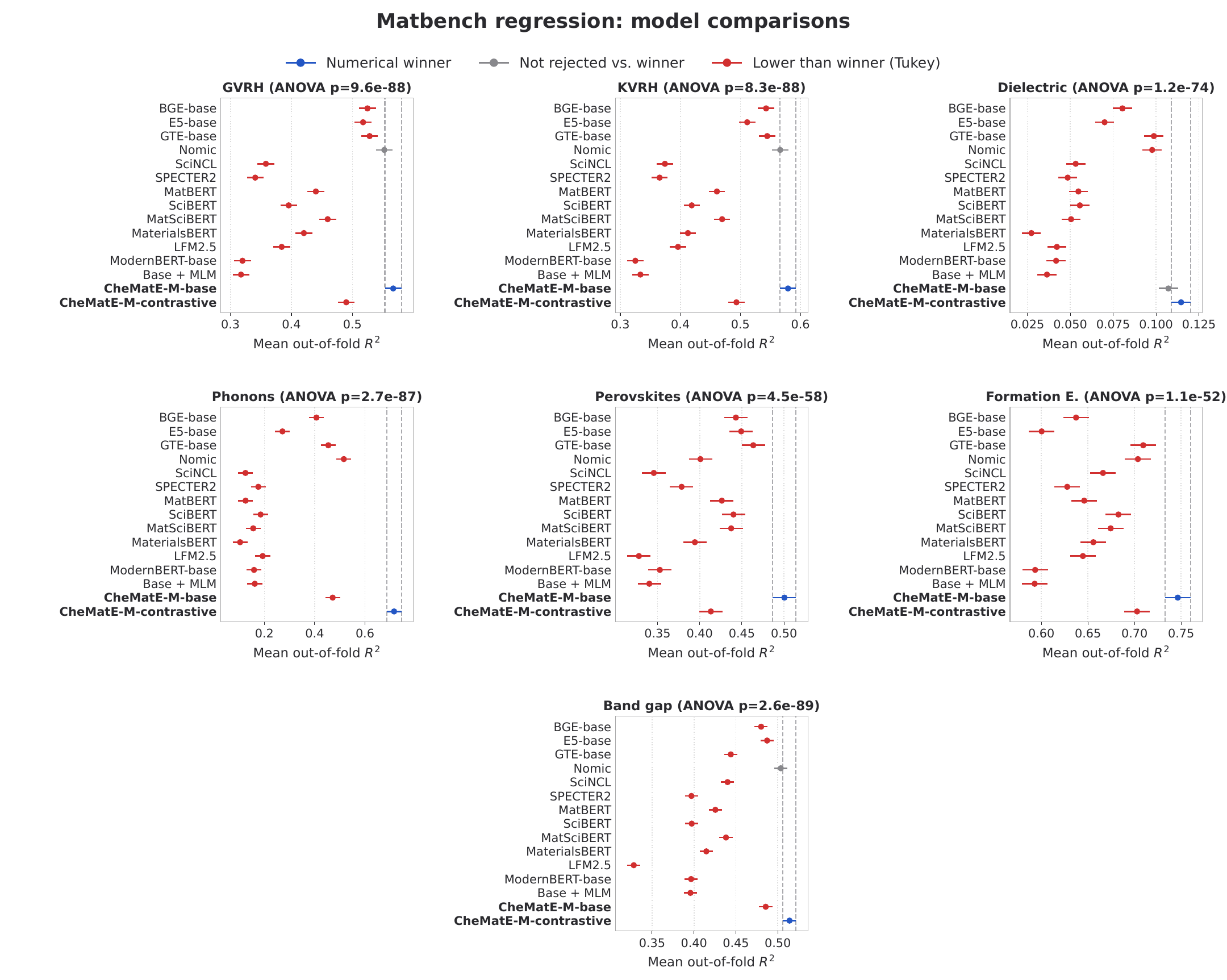}
  \caption{\textbf{Per-task comparison of frozen encoders on seven Matbench regression tasks}, following \citet{ash_practically_2025}. Points show mean out-of-fold $R^2$ across ten probe seeds, and bars show Tukey universal comparison intervals at $\alpha=0.05$ (Appendix~\ref{sec:si_stats}). Blue marks the numerical winner, grey marks encoders not significantly different from the winner, and red marks significantly lower performance. Dashed lines mark the winner's interval boundaries. Panel titles report one-way ANOVA $p$-values. The analysis assumes equal variances and treats probe seeds as observations; it does not capture variation across independently trained encoders.}
  \label{fig:si_tukey}
\end{figure}

Table~\ref{tab:matbench-results} reports the per-task scores behind the aggregate analysis, and Figure~\ref{fig:si_tukey} shows the corresponding Tukey comparisons. A checkpoint of our lineage is the numerical winner on every task: CheMatE-M-base on GVRH, KVRH, perovskites, and formation energy, and CheMatE-M-contrastive on dielectric, phonons, and band gap. On phonons, perovskites, and formation energy, the winner is significantly better than every other encoder. On GVRH, KVRH, and band gap, Nomic is the only encoder not significantly different from the winner, and on dielectric the difference between the two lineage checkpoints is not rejected.

\begin{table}[t]
  \centering
  \caption{\textbf{Frozen linear-probe performance on seven Matbench regression tasks.} Entries report mean out-of-fold $R^2\pm$ sample standard deviation over ten probe seeds. Bold marks the numerical winner of each task, and underlining marks encoders not significantly different from the winner under Tukey HSD ($\alpha=0.05$). In the rank column, bold marks the lowest mean rank and underlining marks the Nemenyi best group ($\alpha=0.05$). Higher $R^2$ and lower mean rank are better.}
  \label{tab:matbench-results}
  \scriptsize
  \setlength{\tabcolsep}{2.5pt}
  \resizebox{\linewidth}{!}{%
  \begin{tabular}{@{}lrrrrrrrr@{}}
    \toprule
    Model & GVRH & KVRH & Diel. & Phon. & Perov. & $E_{\mathrm{f}}$ & $E_{\mathrm{g}}$ & Rank $\downarrow$ \\
    \midrule
    \multicolumn{9}{@{}l}{\textit{External baselines}} \\
    BGE-base      & .5247$\pm$.0153 & .5428$\pm$.0110 & .0804$\pm$.0078 & .4070$\pm$.0480 & .4429$\pm$.0099 & .6372$\pm$.0069 & .4800$\pm$.0095 & \underline{5.43} \\
    E5-base       & .5175$\pm$.0088 & .5112$\pm$.0166 & .0700$\pm$.0056 & .2720$\pm$.0491 & .4492$\pm$.0132 & .6003$\pm$.0295 & .4872$\pm$.0118 & \underline{5.86} \\
    GTE-base      & .5282$\pm$.0105 & .5446$\pm$.0065 & .0987$\pm$.0056 & .4542$\pm$.0484 & .4635$\pm$.0179 & .7093$\pm$.0027 & .4439$\pm$.0075 & \underline{3.29} \\
    Nomic         & \underline{.5522}$\pm$.0122 & \underline{.5662}$\pm$.0110 & .0977$\pm$.0069 & .5158$\pm$.0408 & .4009$\pm$.0258 & .7036$\pm$.0067 & \underline{.5036}$\pm$.0047 & \underline{3.43} \\
    SciNCL        & .3581$\pm$.0331 & .3743$\pm$.0334 & .0532$\pm$.0073 & .1249$\pm$.0364 & .3456$\pm$.0310 & .6661$\pm$.0307 & .4400$\pm$.0069 & 10.57 \\
    SPECTER2      & .3406$\pm$.0179 & .3654$\pm$.0158 & .0485$\pm$.0054 & .1760$\pm$.0369 & .3786$\pm$.0133 & .6277$\pm$.0130 & .3969$\pm$.0071 & 11.57 \\
    MatBERT       & .4401$\pm$.0251 & .4609$\pm$.0169 & .0547$\pm$.0114 & .1254$\pm$.0317 & .4263$\pm$.0088 & .6460$\pm$.0138 & .4255$\pm$.0095 & \underline{8.86} \\
    SciBERT       & .3955$\pm$.0176 & .4190$\pm$.0156 & .0556$\pm$.0096 & .1851$\pm$.0420 & .4401$\pm$.0111 & .6827$\pm$.0189 & .3973$\pm$.0130 & \underline{7.86} \\
    MatSciBERT    & .4595$\pm$.0173 & .4695$\pm$.0119 & .0505$\pm$.0083 & .1557$\pm$.0359 & .4373$\pm$.0092 & .6744$\pm$.0139 & .4382$\pm$.0088 & \underline{8.00} \\
    MaterialsBERT & .4204$\pm$.0071 & .4126$\pm$.0109 & .0273$\pm$.0050 & .1036$\pm$.0279 & .3943$\pm$.0036 & .6558$\pm$.0112 & .4147$\pm$.0065 & 11.00 \\
    LFM2.5        & .3840$\pm$.0159 & .3960$\pm$.0185 & .0422$\pm$.0073 & .1935$\pm$.0291 & .3280$\pm$.0259 & .6446$\pm$.0165 & .3282$\pm$.0214 & 11.57 \\
    \midrule
    \multicolumn{9}{@{}l}{\textit{CheMatE-M training lineage}} \\
    ModernBERT-base       & .3197$\pm$.0182 & .3250$\pm$.0248 & .0418$\pm$.0080 & .1589$\pm$.0392 & .3528$\pm$.0199 & .5933$\pm$.0344 & .3965$\pm$.0106 & 13.14 \\
    Base + MLM            & .3173$\pm$.0232 & .3334$\pm$.0188 & .0364$\pm$.0073 & .1620$\pm$.0314 & .3403$\pm$.0230 & .5928$\pm$.0175 & .3957$\pm$.0125 & 13.71 \\
    CheMatE-M-base        & \underline{\textbf{.5669}}$\pm$.0104 & \underline{\textbf{.5793}}$\pm$.0138 & \underline{.1072}$\pm$.0047 & .4715$\pm$.0473 & \underline{\textbf{.5004}}$\pm$.0173 & \underline{\textbf{.7464}}$\pm$.0056 & .4855$\pm$.0044 & \underline{\textbf{1.86}} \\
    CheMatE-M-contrastive & .4898$\pm$.0133 & .4934$\pm$.0183 & \underline{\textbf{.1146}}$\pm$.0041 & \underline{\textbf{.7156}}$\pm$.0079 & .4133$\pm$.0150 & .7027$\pm$.0070 & \underline{\textbf{.5139}}$\pm$.0029 & \underline{3.86} \\
    \bottomrule
  \end{tabular}}
  \par\vspace{3pt}
  \begin{minipage}{0.99\linewidth}
    \scriptsize
    Encoders are frozen; only the task-specific linear probe is trained. Each seed's $R^2$ is computed from concatenated out-of-fold predictions across the five official folds; standard deviations are across ten seeds, not across folds. $E_{\mathrm{f}}$ and $E_{\mathrm{g}}$ denote formation energy and band gap. Ranks use unrounded seed-mean scores over the seven displayed tasks; JDFT2D is excluded (Table~\ref{tab:jdft2d-r2}). Tukey HSD corrects all 105 model pairs within each task; Nemenyi compares all 15 models across seven task blocks. Friedman $Q=73.57$ (asymptotic $p=4.32\times10^{-10}$); a calibration with 100,000 within-task permutations gives $p_{\mathrm{MC}}\approx1.0\times10^{-5}$. The Nemenyi critical difference is 8.11. Base denotes ModernBERT-base; CheMatE-M-base is Base + MLM + Orb, and CheMatE-M-contrastive additionally includes CL.
  \end{minipage}
\end{table}

\subsection{Retrieval}
\label{sec:si_retrieval}

Table~\ref{tab:retrieval-results} reports bidirectional MRR@10 for all nineteen encoders, including the four stage-presence ablations discussed in Section~\ref{sec:stage_results}. CheMatE-M-contrastive is best on all six tasks and significantly outperforms every other encoder on each ($p_{\mathrm{adj}}\le1.80\times10^{-4}$). Among the ablations, mean MRR@10 rises from 0.608 for Base + CL to 0.640 with MLM, 0.711 with Orb alignment, and 0.792 with both, so each earlier stage strengthens the final text alignment and the two reinforce each other.

\begin{table}[t]
  \centering
  \caption{\textbf{Retrieval performance.} Entries report bidirectional MRR@10 computed from $\ell_2$-normalized embeddings using cosine similarity. Our checkpoints use padding-masked mean pooling, while external baselines retain their native pooling, prefixes, and adapters. Bold and underlined values denote the best and second-best results, respectively. Lower mean rank is better.}
  \label{tab:retrieval-results}
  \scriptsize
  \setlength{\tabcolsep}{4.2pt}
  \renewcommand{\arraystretch}{1.08}
  \begin{tabular}{@{}lrrrrrrr@{}}
    \toprule
    & \multicolumn{1}{c}{MatBind} & \multicolumn{2}{c}{CLaC} & \multicolumn{3}{c}{MatText} & \\
    \cmidrule(lr){2-2}\cmidrule(lr){3-4}\cmidrule(lr){5-7}
    Model & Full & MP & JARVIS & SLICES & CIF-P1 & Local Env. & Rank $\downarrow$ \\
    \midrule
    \multicolumn{8}{@{}l}{\textit{External baselines}} \\
    BGE-base      & .6362 & .4968 & .5056 & .3425 & .4324 & .4289 & 6.33 \\
    E5-base       & .6607 & .2952 & .4151 & .3545 & .4945 & .3152 & 6.50 \\
    GTE-base      & .5338 & .5378 & .5799 & .4153 & .4314 & .3751 & 5.67 \\
    Nomic         & .6369 & \underline{.6849} & \underline{.7017} & \underline{.5002} & .6021 & .5854 & 3.67 \\
    SciNCL        & .1184 & .0345 & .0463 & .0324 & .0714 & .0336 & 10.67 \\
    SPECTER2      & .2091 & .0850 & .0877 & .0420 & .1222 & .0747 & 9.67 \\
    MatBERT       & .0043 & .0042 & .0054 & .0029 & .0014 & .0122 & 14.00 \\
    SciBERT       & .0054 & .0039 & .0045 & .0012 & .0021 & .0038 & 14.67 \\
    MatSciBERT    & .0028 & .0037 & .0042 & .0005 & .0016 & .0021 & 17.17 \\
    MaterialsBERT & .0020 & .0036 & .0043 & .0005 & .0005 & .0011 & 18.17 \\
    LFM2.5        & .0013 & .0041 & .0053 & .0010 & .0024 & .0017 & 15.83 \\
    \midrule
    \multicolumn{8}{@{}l}{\textit{CheMatE-M training lineage}} \\
    ModernBERT-base       & .0022 & .0034 & .0044 & .0005 & .0040 & .0035 & 16.17 \\
    Base + MLM            & .0021 & .0034 & .0045 & .0006 & .0037 & .0036 & 16.00 \\
    CheMatE-M-base        & .0321 & .0051 & .0089 & .0047 & .1556 & .1079 & 11.17 \\
    CheMatE-M-contrastive & \textbf{.9395} & \textbf{.6982} & \textbf{.7457} & \textbf{.5277} & \textbf{.9050} & \textbf{.9336} & \textbf{1.00} \\
    \midrule
    \multicolumn{8}{@{}l}{\textit{Stage-presence ablations}} \\
    Base + Orb       & .0336 & .0054 & .0097 & .0052 & .1824 & .1007 & 10.50 \\
    Base + CL        & .9082 & .4099 & .5122 & .1401 & .8104 & .8696 & 5.33 \\
    Base + MLM + CL  & .9072 & .4906 & .5636 & .1502 & .8360 & \underline{.8913} & 4.50 \\
    Base + Orb + CL  & \underline{.9216} & .5746 & .6551 & .3458 & \underline{.8770} & .8894 & \underline{3.00} \\
    \bottomrule
  \end{tabular}
  \par\vspace{3pt}
  \begin{minipage}{0.99\linewidth}
    \scriptsize
    Base denotes \texttt{answerdotai/ModernBERT-base}; CheMatE-M-base is Base + MLM + Orb, and CheMatE-M-contrastive additionally includes CL. Baseline names abbreviate BGE-base-en-v1.5, E5-base-v2, GTE-base-en-v1.5, Nomic-embed-text-v1.5, SPECTER2-proximity, and LFM2.5-Encoder-230M. CLaC uses deterministic 1,024-candidate pools, whereas MatBind and MatText use their complete test pools. Ranks are computed over all 19 encoders from unrounded scores. CheMatE-M-contrastive significantly outperforms every other model on all six tasks under Holm-corrected paired randomization tests ($p_{\mathrm{adj}}\le1.80\times10^{-4}$ throughout).
  \end{minipage}
\end{table}

\subsection{Aggregate ranks}
\label{sec:si_cd}

\begin{figure}[t]
  \centering
  \includegraphics[width=\linewidth,height=.7\textheight,keepaspectratio]{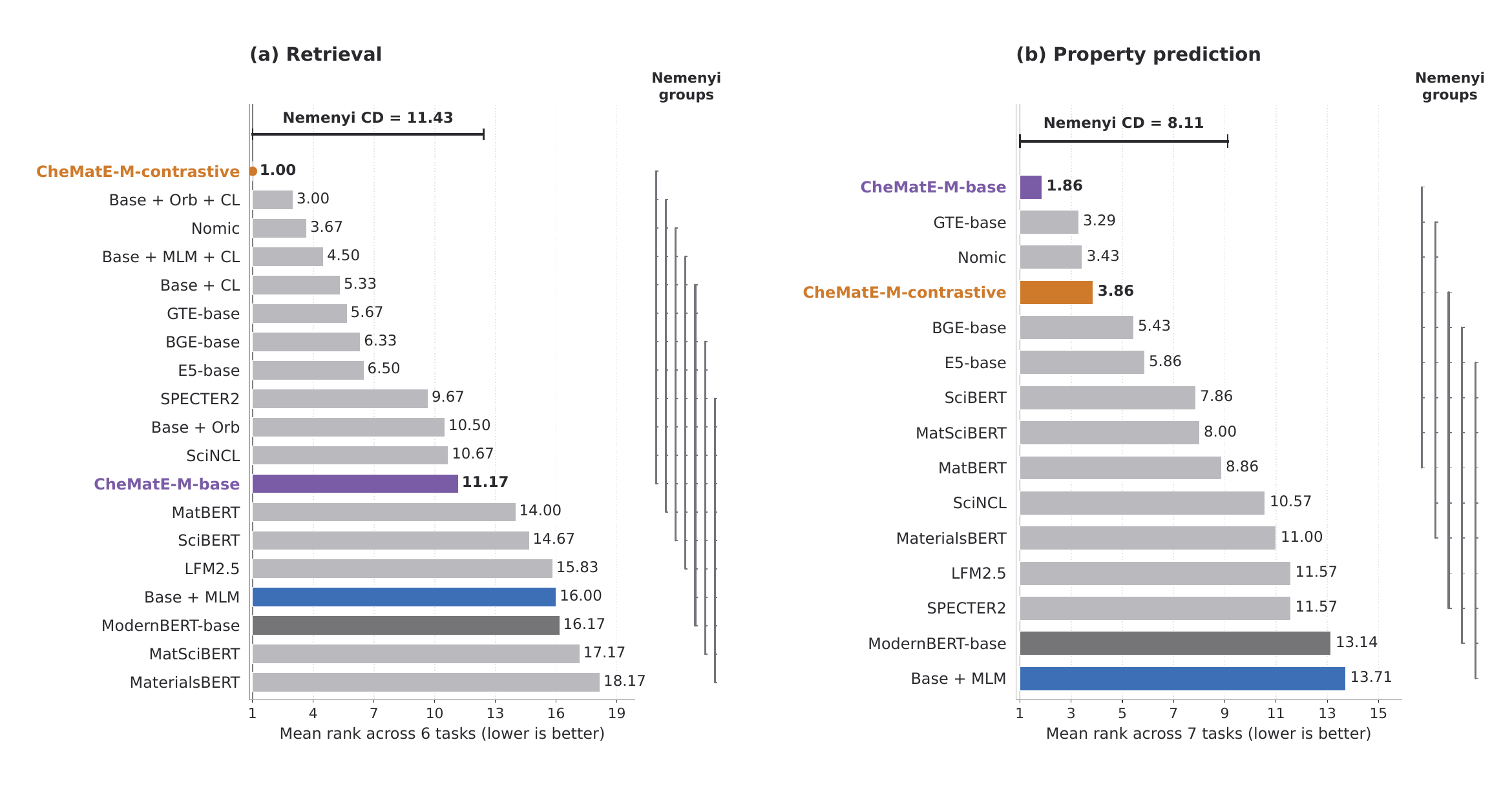}
  \caption{\textbf{Critical-difference diagrams for retrieval and property prediction.} Mean ranks of (a) nineteen encoders over six retrieval tasks and (b) fifteen encoders over seven Matbench regression tasks; lower is better. Retrieval ranks use bidirectional MRR@10, and regression ranks use mean out-of-fold $R^2$ over ten probe seeds, both computed from unrounded scores. Horizontal bars show the Nemenyi critical difference at $\alpha=0.05$ (11.43 and 8.11), and brackets mark maximal groups of encoders whose pairwise differences are not significant; nonrejection does not establish equivalence. Mean ranks are not comparable across panels, which use different model sets. Statistical details are given in Appendix~\ref{sec:si_stats}.}
  \label{fig:si_cd}
\end{figure}

Figure~\ref{fig:si_cd} summarizes both task families with critical-difference diagrams. For property prediction, the Friedman test rejects equal mean ranks ($Q=73.57$, $p=4.3\times10^{-10}$; permutation $p\approx1.0\times10^{-5}$). CheMatE-M-base has the lowest mean rank (1.86) and is significantly better than ModernBERT-base (13.14), Base + MLM (13.71), and four external encoders (SciNCL, MaterialsBERT, LFM2.5, and SPECTER2), whose mean ranks exceed its own by more than the critical difference of 8.11. The remaining external encoders fall within the best group.

For retrieval ($Q=100.93$, $p=1.5\times10^{-13}$), CheMatE-M-contrastive ranks first on all six tasks (mean rank 1.00). With nineteen encoders and only six tasks, the critical difference is 11.43, so the Nemenyi test separates it only from encoders with a mean rank above 12.43: MatBERT, SciBERT, LFM2.5, Base + MLM, ModernBERT-base, MatSciBERT, and MaterialsBERT. Its advantage over every other encoder is nevertheless significant on each individual task (Table~\ref{tab:retrieval-results}). The per-task and aggregate tests use different statistical units, comparison families, and assumptions, so their results answer different questions.

\subsection{Additional Matbench tasks}
\label{sec:si_matbench_extra}

Table~\ref{tab:matbench-results} covers the seven regression tasks used in the aggregate analysis. JDFT2D is reported separately from the seven-task aggregate (Table~\ref{tab:jdft2d-r2}) because its small dataset is not informative for comparing encoders: with about 460 training materials per fold, probes barely improve on predicting the mean even with standardized targets, and $R^2$ is near zero for all encoders. \texttt{is\_metal} is reported separately because it is a classification task, scored with balanced accuracy, weighted F1, and ROC-AUC (Table~\ref{tab:matbench-classification}). On \texttt{is\_metal}, CheMatE-M-base is best on all three metrics and CheMatE-M-contrastive is second or tied for second. As on regression, Orb alignment produces the largest gain, raising balanced accuracy from 0.8075 to 0.8273. 

\begin{table}[t]
  \centering
  \caption{\textbf{Matbench JDFT2D.} Mean $R^2$ over ten probe seeds. Bold denotes the numerical winner. Higher is better.}
  \label{tab:jdft2d-r2}
  \small
  \begin{tabular}{@{}lr@{}}
    \toprule
    Model & $R^2$ \\
    \midrule
    BGE-base      & $-0.0070$ \\
    E5-base       & $-0.0111$ \\
    GTE-base      & $\mathbf{0.0381}$ \\
    Nomic         & $-0.0142$ \\
    SciNCL        & $-0.0161$ \\
    SPECTER2      & $-0.0179$ \\
    MatBERT       & $0.0041$ \\
    SciBERT       & $0.0078$ \\
    MatSciBERT    & $0.0099$ \\
    MaterialsBERT & $0.0062$ \\
    LFM2.5        & $0.0106$ \\
    \midrule
    ModernBERT-base       & $-0.0134$ \\
    Base + MLM            & $-0.0155$ \\
    CheMatE-M-base        & $0.0061$ \\
    CheMatE-M-contrastive & $-0.0288$ \\
    \bottomrule
  \end{tabular}
\end{table}

\begin{table}[t]
  \centering
  \caption{\textbf{Matbench \texttt{is\_metal} classification.} Bold and underlined values denote the best and second-best results, respectively. Higher is better.}
  \label{tab:matbench-classification}
  \small
  \setlength{\tabcolsep}{3.5pt}
  \begin{tabular}{@{}lrrr@{}}
    \toprule
    Model & Balanced accuracy & Weighted F1 & ROC-AUC \\
    \midrule
    BGE-base      & 0.8249 & \underline{0.8332} & 0.9023 \\
    E5-base       & 0.8202 & 0.8280 & 0.8998 \\
    GTE-base      & 0.8203 & 0.8288 & 0.8987 \\
    Nomic         & 0.8237 & 0.8317 & \underline{0.9029} \\
    SciNCL        & 0.8078 & 0.8168 & 0.8882 \\
    SPECTER2      & 0.8003 & 0.8096 & 0.8813 \\
    MatBERT       & 0.8131 & 0.8221 & 0.8935 \\
    SciBERT       & 0.8046 & 0.8134 & 0.8852 \\
    MatSciBERT    & 0.8054 & 0.8134 & 0.8831 \\
    MaterialsBERT & 0.8070 & 0.8164 & 0.8865 \\
    LFM2.5        & 0.7878 & 0.7884 & 0.8716 \\
    \midrule
    ModernBERT-base       & 0.8070 & 0.8150 & 0.8886 \\
    Base + MLM            & 0.8075 & 0.8156 & 0.8891 \\
    CheMatE-M-base        & \textbf{0.8273} & \textbf{0.8359} & \textbf{0.9069} \\
    CheMatE-M-contrastive & \underline{0.8267} & \underline{0.8332} & \underline{0.9029} \\
    \bottomrule
  \end{tabular}
\end{table}

\subsection{CIF-input evaluation: per-task results}
\label{sec:si_cif_ablation}

Tables~\ref{tab:si_cif_regression} and~\ref{tab:si_cif_retrieval} report the per-task scores of the CIF-input evaluation described in Section~\ref{sec:robustness}; Table~\ref{tab:robustness-ranks} summarizes them as aggregate ranks. Our checkpoints convert each CIF to Mat2Seq before encoding, while ModernBERT-base and the external baselines encode the CIF directly.

\begin{table}[t]
  \centering
  \caption{\textbf{CIF-input regression results.} Mean test $R^2$ across ten probe seeds on 1,000 examples per task (800 training, 200 test, from Matbench fold~0). Higher scores and lower mean ranks are better.}
  \label{tab:si_cif_regression}
  \scriptsize
  \setlength{\tabcolsep}{3pt}
  \begin{tabular}{@{}lrrrrrrrr@{}}
    \toprule
    Model & GVRH & KVRH & Diel. & Phon. & Perov. & $E_{\mathrm{f}}$ & $E_{\mathrm{g}}$ & Rank $\downarrow$ \\
    \midrule
    \multicolumn{9}{@{}l}{\textit{External baselines}} \\
    BGE-base      & 0.2578 & 0.2398 & 0.0842 & 0.1252 & 0.1637 & 0.3901 & 0.1658 & 5.57 \\
    E5-base       & 0.1834 & 0.1551 & 0.1021 & 0.0928 & 0.0829 & 0.2030 & $-0.0453$ & 8.86 \\
    GTE-base      & 0.3799 & 0.3583 & 0.1269 & 0.3388 & 0.2357 & 0.5481 & 0.2812 & 3.14 \\
    Nomic         & 0.3101 & 0.2454 & 0.1349 & 0.2468 & 0.1791 & 0.4786 & 0.0992 & 4.43 \\
    SciNCL        & 0.1979 & 0.1059 & 0.1627 & 0.1202 & 0.0242 & 0.2991 & 0.0173 & 8.43 \\
    SPECTER2      & 0.2309 & 0.1717 & 0.1631 & 0.2559 & 0.0703 & 0.4078 & 0.1313 & 5.29 \\
    MatBERT       & 0.0813 & 0.0778 & $-0.0041$ & 0.0189 & 0.0135 & 0.1598 & 0.0201 & 12.29 \\
    SciBERT       & 0.0295 & 0.0528 & 0.0471 & 0.0625 & 0.0251 & 0.1299 & 0.0551 & 11.43 \\
    MatSciBERT    & 0.0974 & 0.0884 & 0.0446 & 0.0008 & 0.0213 & 0.1846 & 0.0573 & 10.71 \\
    MaterialsBERT & 0.0403 & 0.0609 & 0.0018 & 0.0491 & 0.0401 & 0.2045 & 0.0417 & 11.14 \\
    LFM2.5        & 0.1623 & 0.1453 & $-0.0187$ & 0.1294 & 0.1169 & 0.2564 & 0.0698 & 8.43 \\
    \midrule
    \multicolumn{9}{@{}l}{\textit{CheMatE-M training lineage}} \\
    ModernBERT-base       & 0.0284 & 0.0449 & 0.0069 & $-0.0196$ & $-0.0125$ & 0.0739 & $-0.0526$ & 14.29 \\
    Base + MLM            & 0.0746 & 0.0739 & 0.0042 & 0.0279 & 0.1359 & 0.1414 & 0.0329 & 11.00 \\
    CheMatE-M-base        & 0.4297 & 0.4581 & \textbf{0.2095} & 0.4791 & 0.3816 & \textbf{0.6652} & 0.2959 & \textbf{1.71} \\
    CheMatE-M-contrastive & \textbf{0.4473} & \textbf{0.4629} & $-0.2358$ & \textbf{0.6509} & \textbf{0.3822} & 0.5195 & \textbf{0.3241} & 3.29 \\
    \bottomrule
  \end{tabular}
\end{table}

\begin{table}[t]
  \centering
  \caption{\textbf{CIF-input retrieval results.} Bidirectional MRR@10 over 1,000 paired candidates per task. Mean ranks include CIF-P1; Table~\ref{tab:robustness-ranks} reports ranks without it, since CIF-P1 is uninformative for our checkpoints under CIF inputs (Section~\ref{sec:robustness}). Higher scores and lower mean ranks are better.}
  \label{tab:si_cif_retrieval}
  \scriptsize
  \setlength{\tabcolsep}{3.5pt}
  \begin{tabular}{@{}lrrrrrrr@{}}
    \toprule
    Model & MatBind & CLaC-MP & CLaC-JARVIS & SLICES & CIF-P1 & Local Env. & Rank $\downarrow$ \\
    \midrule
    \multicolumn{8}{@{}l}{\textit{External baselines}} \\
    BGE-base      & 0.6972 & 0.5904 & 0.6882 & 0.6520 & 0.9988 & 0.5279 & 4.50 \\
    E5-base       & 0.9131 & 0.5391 & 0.6424 & 0.7540 & 0.9983 & 0.6128 & 4.00 \\
    GTE-base      & 0.9114 & 0.8664 & 0.9253 & \textbf{0.8760} & 0.9970 & 0.6792 & 3.00 \\
    Nomic         & 0.9282 & \textbf{0.9035} & \textbf{0.9307} & 0.7408 & 0.9975 & 0.7041 & 2.50 \\
    SciNCL        & 0.2906 & 0.0299 & 0.0384 & 0.3208 & 0.9958 & 0.2598 & 7.17 \\
    SPECTER2      & 0.8060 & 0.3529 & 0.2716 & 0.3579 & 0.9935 & 0.2871 & 6.33 \\
    MatBERT       & 0.0128 & 0.0048 & 0.0059 & 0.0156 & 0.7271 & 0.0444 & 11.00 \\
    SciBERT       & 0.0149 & 0.0045 & 0.0043 & 0.0282 & 0.7231 & 0.0671 & 11.00 \\
    MatSciBERT    & 0.0143 & 0.0054 & 0.0047 & 0.0049 & 0.7036 & 0.0097 & 12.67 \\
    MaterialsBERT & 0.0061 & 0.0052 & 0.0047 & 0.0085 & 0.6513 & 0.0244 & 13.33 \\
    LFM2.5        & 0.0150 & 0.0123 & 0.0098 & 0.0135 & 0.6985 & 0.0453 & 10.33 \\
    \midrule
    \multicolumn{8}{@{}l}{\textit{CheMatE-M training lineage}} \\
    ModernBERT-base       & 0.0081 & 0.0042 & 0.0039 & 0.0079 & 0.7185 & 0.0560 & 13.17 \\
    Base + MLM            & 0.0100 & 0.0041 & 0.0051 & 0.0083 & 0.8497 & 0.0376 & 12.33 \\
    CheMatE-M-base        & 0.1328 & 0.0099 & 0.0195 & 0.0692 & \textbf{0.9998} & 0.6357 & 6.42 \\
    CheMatE-M-contrastive & \textbf{0.9799} & 0.7010 & 0.6235 & 0.8718 & \textbf{0.9998} & \textbf{0.9908} & \textbf{2.25} \\
    \bottomrule
  \end{tabular}
\end{table}

\clearpage
\newpage

\subsection{Embedding space analysis}
\label{sec:si_tsne}

\begin{figure}[t]
  \centering
  \includegraphics[width=\linewidth]{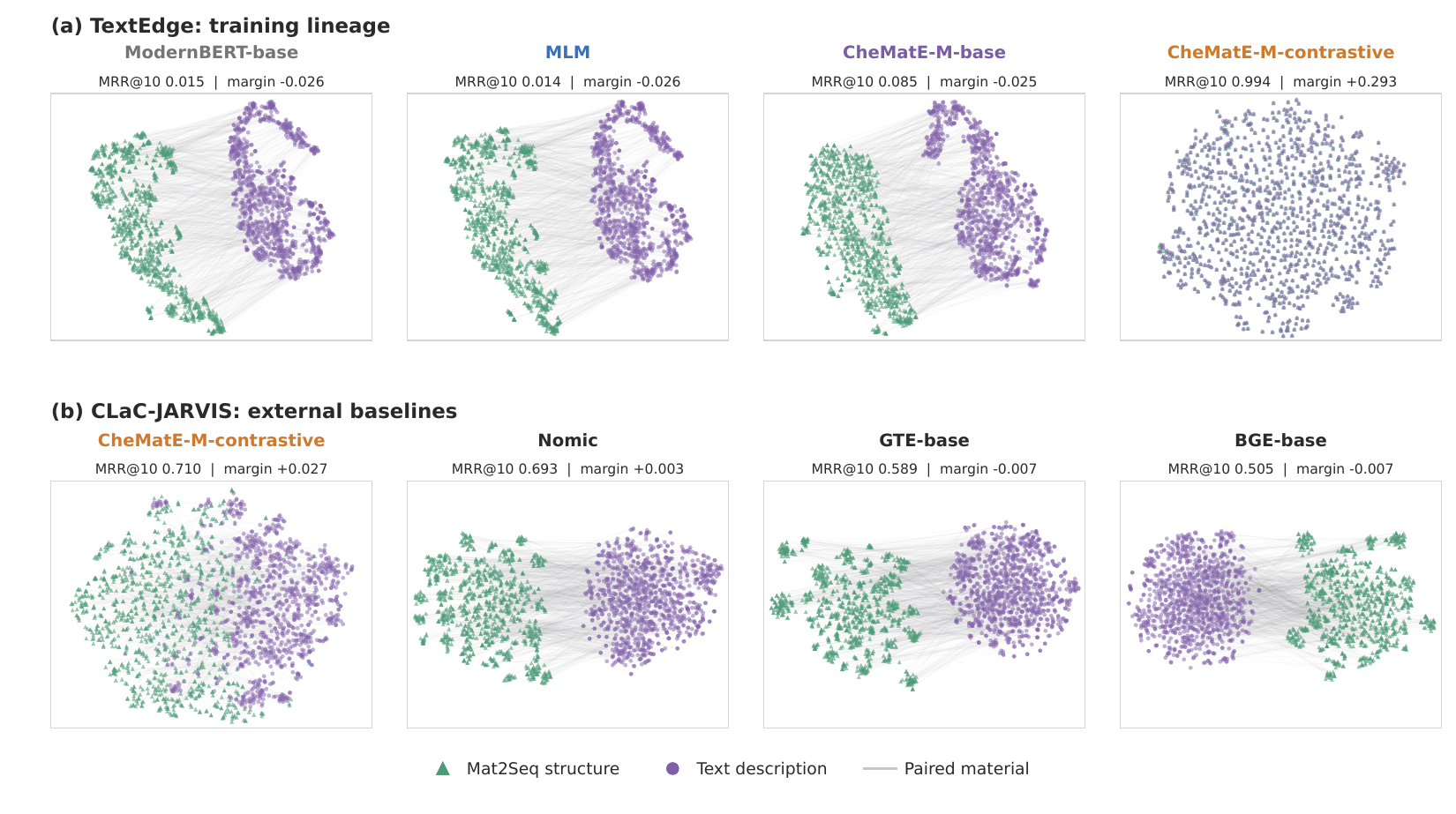}
  \caption{
  \textbf{Structure-to-text embedding geometry.}
  Joint t-SNE projections of Mat2Seq structures and their paired text
  descriptions. (a) Four checkpoints of the training lineage on a
  TextEdge test sample. (b) CheMatE-M-contrastive and three external
  encoders on a CLaC-JARVIS sample. Each sample contains 1,024 paired
  materials. Green triangles represent structures, purple circles
  represent text, and gray lines connect representations of the same
  material. MRR@10 and the positive-to-hardest-negative cosine margin
  are averaged across retrieval directions and computed in the original
  normalized embedding spaces for the displayed samples. Each projection
  is fitted independently; positions and distances are therefore not
  directly comparable across panels.
  }
  \label{fig:retrieval-tsne}
\end{figure}

We use t-SNE~\citep{vanDerMaaten2008tsnev2} to examine how the
structure--text embedding space changes during training and how the final
model compares with external baselines
(Figure~\ref{fig:retrieval-tsne}). On the TextEdge sample,
ModernBERT-base and Base + MLM place Mat2Seq structures and their
descriptions in largely separate regions. This separation remains after
Orb alignment, while text alignment brings the two modalities together.
The sample-level mean positive-to-hardest-negative cosine margin rises
from $-0.025$ for CheMatE-M-base to $0.293$ for
CheMatE-M-contrastive.

On the CLaC-JARVIS sample, the external baselines show largely
separate structure and text regions, whereas CheMatE-M-contrastive shows
greater overlap. Its mean positive-to-hardest-negative margin is $0.027$,
compared with $0.003$ for Nomic and $-0.007$ for both GTE-base and
BGE-base. These margins and the displayed MRR@10 values are computed in
the original embedding spaces for the sampled materials. The t-SNE
projections provide a qualitative view of the representations. Each projection is fitted jointly to the 2,048 structure and text embeddings of one encoder, using cosine distance, perplexity 30, and PCA initialization. The TextEdge sample is drawn with a fixed seed from the test split, and the CLaC-JARVIS sample is one of its fixed 1,024-candidate pools.

\subsection{Token efficiency of Mat2Seq}
\label{sec:si_token_efficiency}

We compared CIF and Mat2Seq lengths across the seven Matbench regression tasks and four retrieval datasets, without length-based filtering. Each structure was written as a CIF and converted to Mat2Seq with our preprocessing pipeline. Both representations were tokenized with the CheMatE-M tokenizer, including special tokens, without padding or truncation. We define the token reduction as $1-\sum_i L_i^{\mathrm{Mat2Seq}}/\sum_i L_i^{\mathrm{CIF}}$, where $L_i$ is the tokenized length of record~$i$. Across 495,467 paired records, Mat2Seq shortens the input from 1,033.2 to 265.0 tokens on average, a reduction of 74.35\% (Table~\ref{tab:token-efficiency}). The reduction ranges from 68.31\% on MatBind to 91.23\% on the two elastic-moduli tasks. Of the 410,585 CIFs (82.87\%) that exceed 512 tokens, Mat2Seq brings 362,376 (88.26\%) within this budget. The fraction of inputs that fit therefore rises from 17.13\% to 90.27\%. The remaining 48,209 records (9.73\%) are still truncated in our main evaluation. The analysis excludes 107 records with unavailable structures or failed conversions.

\begin{table}[H]
  \centering
  \caption{\textbf{Token efficiency of Mat2Seq relative to CIF.} Lengths are mean numbers of tokens per record under the CheMatE-M tokenizer, including special tokens, without padding or truncation. Token reduction is $1-\sum_i L_i^{\mathrm{Mat2Seq}}/\sum_i L_i^{\mathrm{CIF}}$. GVRH and KVRH modulus share the same structures. The three MatText tasks are counted once.}
  \label{tab:token-efficiency}
  \small
  \begin{tabular}{@{}lrrrr@{}}
    \toprule
    & & \multicolumn{2}{c}{Mean length (tokens)} & \\
    \cmidrule(lr){3-4}
    Task & Paired records & CIF & Mat2Seq & Token reduction \\
    \midrule
    \multicolumn{5}{@{}l}{\textit{Matbench}} \\
    GVRH modulus    & 10,987  & 1,441.1 & 126.3 & 91.23\% \\
    KVRH modulus     & 10,987  & 1,441.1 & 126.3 & 91.23\% \\
    Dielectric       & 4,764   & 829.7   & 183.5 & 77.89\% \\
    Phonons          & 1,265   & 1,116.2 & 122.7 & 89.01\% \\
    Perovskites      & 18,928  & 487.1   & 138.7 & 71.53\% \\
    Formation energy & 132,752 & 1,076.1 & 294.9 & 72.59\% \\
    Band gap         & 106,113 & 1,098.5 & 303.9 & 72.33\% \\
    \midrule
    \multicolumn{5}{@{}l}{\textit{Retrieval}} \\
    MatBind          & 7,622   & 1,164.1 & 368.9 & 68.31\% \\
    CLaC-MP          & 126,335 & 1,099.0 & 300.2 & 72.69\% \\
    CLaC-JARVIS      & 55,718  & 857.2   & 181.5 & 78.83\% \\
    MatText          & 19,996  & 538.9   & 131.6 & 75.57\% \\
    \midrule
    Overall          & 495,467 & 1,033.2 & 265.0 & \textbf{74.35\%} \\
    \bottomrule
  \end{tabular}
\end{table}

\end{document}